\documentclass{aastex631}

\usepackage{amsmath}

\begin{document}

\title{Exploring Upward-Propagating Acoustic Waves Through Spectral Line Dynamics using 3D RHD Simulations of the Lower Solar Atmosphere}

\author{Jessica Hamilton}
\affiliation{Georgia State University \\
25 Park Place, Suite 605 \\
Atlanta, GA 30303, USA}

\author{Viacheslav Sadykov}
\affiliation{Georgia State University \\
25 Park Place, Suite 605 \\
Atlanta, GA 30303, USA}

\author{Irina N. Kitiashvili}
\affiliation{NASA Ames Research Center \\
Moffett Field, CA 94035, USA}

\author{Oana Vesa}
\affiliation{Stanford University\\
W. W. Hansen Experimental Physics Laboratory\\
Stanford, CA, 94305, USA}



\begin{abstract}
Accurate observational diagnostics of upward-propagating acoustic waves in the lower solar atmosphere are essential to evaluate their contribution to chromospheric heating, yet interpreting spectral line dynamics remains challenging. In this work, we evaluate the reliability and spatial resolution dependence of common Doppler velocity diagnostics for upward-propagating acoustic waves using 3D radiative hydrodynamic simulations of a 6.4\,Mm$\times$6.4\,Mm$\times$5.2\,Mm quiet-Sun domain using StellarBox code, including $\sim$1\,Mm of the lower solar atmosphere. Using RH1.5D radiative transfer code, we synthesize five spectral lines, Fe I $6173\, \text{\r{A}}$, $6301\, \text{\r{A}}$, and $6302\, \text{\r{A}}$ (formed at 0 - 300\,km) and Na I Doublet, $5890\, \text{\r{A}}$ and $5896\, \text{\r{A}}$ (500 - 1000\,km), with varying spatial resolutions. While all Fe I and Na I pairs yield consistent cross-spectra and phase differences, signature strength of upward-propagating acoustic waves across both the evanescent and freely propagating regimes depend strongly on spatial resolution. Phase differences in the 6-7\,mHz range reach a stable maximum at a resolution of $\sim$ 1.5\,Mm. Formation height separation of 285$\pm$12\,km retrieved from phase differences is consistent with values inferred from hydrodynamic velocities. However, at frequencies $\gtrsim$ 8\,mHz, Doppler velocity power spectra and phase differences significantly decouple from ones obtained from hydrodynamic velocities at the strongest correlated heights. We discuss possible causes, including spectral line formation effects and reduced vertical velocity–density phase coherence at high frequencies. This indicates that Doppler shift observations should be interpreted with caution for inferring acoustic wave properties at those frequencies.

\end{abstract}



\section{Introduction} \label{sec:intro}

The variation of temperature with height in the solar atmosphere has an unusual behavior. In the photosphere, the temperature initially decreases with height down to $\sim$4000-4500\,K \citep{Altrock1972tempmin} at the temperature minimum (located at $\sim$500\,km above the nominal photosphere). However, above this point, the temperature starts to increase. In the chromosphere, for example, the temperature rises to $\sim10,000$\,K after the temperature minimum, and even higher temperatures, on the order of $\sim$10$^{6}$\,K, are produced past the transition region in the corona \citep[e.g.,][]{Beck2013,Kumar2023,Kumar2023b}. These phenomena are broadly known as the chromospheric and coronal heating problem. Through many investigations over the last several decades, two viable processes explaining the temperature behavior with height gained popularity: spontaneous small-scale magnetic reconnection events (often referred to as nanoflares), and the propagation and dissipation of magnetohydrodynamics (MHD) waves \citep[eg,][]{Jess2023, Judge2024}. The partitioning of the energy contributions between these mechanisms remains unknown.

Analyzing wave propagation and related energy deposit content will aid in constraining the mechanism behind the chromospheric heating \citep{Pereira2015}. A variety of observational studies address this. In particular, \citet{Bahauddin2024} investigated acoustic waves and their potential sources through observations obtained from Daniel K. Inouye Solar Telescope \citep[DKIST,][]{Rimmele2020} using the Visible Broadband Imager \citep[VBI,][]{Woger2021}, and found evidence of acoustic waves propagating from the photosphere to the chromosphere which potentially supplies acoustic energy by means of shock interaction with downward plasma flows. They state that flow interactions between downward moving plasma and up-flowing granules can excite acoustic waves in the convective overshoot region which can propagate to the chromosphere. \citet{Koyama2024} observed a plage region with Fe\,I\,$6301.5\,\text{\r{A}}$ and $6302.5\, \text{\r{A}}$ spectral lines by the Spectropolarimeter at the Solar Optical Telescope \citep[SOT,][]{Tsuneta2008HinodeSOTSP} onboard Hinode satellite simultaneously with observations of the Mg\,II line wings and line core with the Interface Region Imaging Spectrograph \citep[IRIS,][]{DePontieu2014IRIS} to carry out analysis from the photosphere to the upper chromosphere to determine the dependence of the energy dissipation on the magnetic field inclination and frequency. They found the energy flux deposited into the solar chromosphere is dependent upon magnetic field strength and inclination angle: magnetic field strength greater than 600\,G and inclination angle larger than 40 degrees resulted in increased energy deposit in the chromosphere, whereas at smaller magnetic field strengths, the wave dissipation occurs in the photosphere. 

\citet{Vesa2023} analyzed Doppler velocities and intensity variations of photospheric spectral lines and explored how propagating acoustic-gravity waves carry energy through the solar atmosphere. Their study highlights the magnitude and distribution of phase differences of spectral line oscillations, formed at different heights, depends on the diagnostic approach (i.e., whether their Doppler velocity or intensity are considered). Their observations also show acoustic gravity waves carrying energy to the lower chromosphere and suggest a better understanding of radiative damping is needed to explore energy deposition. \citet{BelloGonzlez2009} suggested that acoustic waves can carry over half of the necessary energy flux from the upper photosphere to the lower chromosphere to explain the chromospheric heating. They also noted that different acoustic sources may play a vital role in producing the acoustic waves capable of carrying the energy flux. It has been noted in several studies that the waves with $\geq{}10$\,mHz frequencies may be necessary to fill in the missing acoustic flux \citep{BelloGonzlez2009,BelloGonzlez2010,Sobotka2016}. Yet, high frequency acoustic waves between 200\,km and 600\,km exhibit a dampening or a potential decoupling of phase-shifts between the atmospheric layers at high frequencies, which may question their role in supplying acoustic energy flux to the lower chromospheric layers \citep{Fleck2021}.

Modern observational facilities, such as DKIST and the Goode Solar Telescope \citep[GST,][]{GST_Goode2012}, offer the way to observe the solar atmosphere and the dynamical processes therein in the very high spatial resolution of $\sim$20-50\,km and can potentially help resolve the atmospheric heating problem and improve the wave diagnostics. Nevertheless, the data still requires careful interpretation. One possible avenue is to employ the realistic simulations of the solar atmosphere to aid in determining and constraining the mechanisms behind such phenomena \citep[i.e., MHD waves, shocks, localized episodes of heating, etc.,][]{Kitiashvili2012b, Kitiashvili2014, Fleck2021, Sadykov2021}. One can study wave propagation by combining radiative transport with these realistic atmospheric models to synthesize spectra and evaluate spectral line dynamics \citep{Criscuoli2020}. The morphology of synthesized spectral lines offers an avenue to diagnose the effects of acoustic waves propagating through different layers of the atmosphere in which they form, if linked to the actual physical properties of the atmosphere. Such diagnostics make it possible to monitor changes in physical characteristics of the environment, such as density and temperature profiles, and potentially energy flux and its variations.

There are many efforts to constrict such diagnostics in literature. Here, we mention some of them. Although not synthesizing spectral lines directly, \citet{Fleck2021} explored the dynamics of acoustic-gravity waves from the upper photosphere to the lower chromosphere using several realistic simulations: Bifrost \citep{Bifrost_1, Bifrost_2}, CO5BOLD \citep{CO5BOLD}, MANCHA3D \citep{MANCHA3D_1, MANCHA3D_2, MANCHA3D_3}, and MURaM \citep{MURaM_1, MURaM_2}. They noted similar power distributions and phase differences across all models, apart from some variations at higher frequencies with respect to the strength of the power excess and the phase speeds/phase differences. \citet{Kitiashvili2015} and \citet{Waidele2023} offer essential comparative insights on the lower photosphere dynamics using the publicly available StellarBox \citep{Wray2015} simulation results. Specifically, \citet{Waidele2023} investigated phase-shifts of propagating acoustic waves at various viewing angles in the lower solar atmosphere by synthesizing Fe\,I\,$6173\,\text{\r{A}}$ spectral line and calculating its Doppler shifts at different intensity levels. They demonstrated that these phase-shifts are directly associated with the height difference between the atmospheric layers and non-evanescent acoustic waves in the photosphere. Following this, \citet{Waidele2023} compared the phase-shifts from the simulation results to the observations of Fe\,I\,6173\,\text{\r{A}} line made with the Interferometric BIdimensional Spectropolarimeter instrument \citep[IBIS;][]{Cavallini2006} at the Dunn Solar Telescope \citep[DST;][]{DST_Dunn1969} and found non-zero phase-shifts dependent on the frequency and disk location. They also found differences between simulated Doppler, plasma, and observed velocities, suggesting these discrepancies are frequency-dependent and may stem from the variation between optical depth and physical height in the atmosphere. \citet{Molnar2023} studied the propagation of the high-frequency acoustic waves in the solar upper photosphere and chromosphere using the data from the IRIS and IBIS, and interpreted them through the comparison with Bifrost radiative MHD simulations \citep{Gudiksen2011Bifrost}. The primary conclusion was that the observationally-inferred wave energy fluxes were not sufficient to maintain the solar chromosphere.

Despite the studies discussed above, some questions are still not addressed. First, it is still an open question of how (and whether) the signatures of the upward-propagating acoustic waves depend on the spatial resolution of the presumed observing instrument. Second, it is still unclear how the inferences retrieved from the line profile measurements are related to the actual properties of the acoustic waves (i.e., whether the diagnostic constructed based on the spectroscopic observations is reliable, and in what frequency regimes it works). This paper addresses the two questions by examining the phase difference and cross-spectra of several synthesized spectral lines formed throughout the photosphere and directly linking their properties to the atmospheric oscillations.
  
The paper is structured as follows. In Section~\ref{sec:Approach}, we describe our approach to analyze acoustic waves in the lower solar atmosphere, the realistic StellarBox radiative hydrodynamic simulations, and the RH1.5D radiative transfer code. This section also includes the analysis of the computational settings needed for accurate modeling of spectral lines. Section~\ref{sec:Analysis} presents the overall analysis results, including the modeled cross-spectra, power spectra, and phase differences for the different spectral line combinations. We also compare Doppler velocities and actual hydrodynamic plasma velocities in the modeled atmosphere. Following the analysis, we discuss the results and the corresponding diagnostics. The conclusions and potential future developments are summarized in Section~\ref{sec:Future}.

\section{Approach} \label{sec:Approach}

In this work, we explore the wave propagation in the 3D radiative hydrodynamic simulations of the solar atmosphere done with the StellarBox code \citep{Kitiashvili2015, Wray2015} through the synthesis of several Fe~I and Na~I spectral lines with the RH1.5D radiative transfer code \citep{Uitenbroek2001, Pereira2015}. Below, we describe in detail the computational setting of RH1.5D, as well as the properties of the particular StellarBox simulation results that we utilize.

\subsection{Radiative Transfer Code Configuration} \label{sec:configuration}

The RH1.5D radiative transfer code \citep{Uitenbroek2001, Pereira2015} solves a non-local, non-linear system of radiative transfer and atomic populations equations \citep{Rybicki1991A&A...245..171R,Rybicki1992A&A...262..209R} under the assumption of local thermodynamic equilibrium (LTE) and statistical equilibrium (unchanged atomic populations with time) along with the mass and charge conservation. The RH1.5D code operates in the plane-parallel atmosphere approximation and can be run column by column for the 3D atmosphere slab. Before applying the code to 3D simulations, we configure the following options: (1) the use of the LTE assumption against the statistical equilibrium, (2) the number of times the Saha ionization equation needs to be solved for free electrons, and (3) the number of species needed to be included in the calculations. To determine the RH1.5D options suitable for this work, we utilize the FALC 1D atmospheric model \citep{Fontenla1993} and focus on the spectral lines of interest (Fe I 6173\, \text{\r{A}} \citep[formed between 0-300 km,]{Fleck2011}, Fe I 6301\, \text{\r{A}} and 6302\,\text{\r{A}} \citep[formed between 0-300 km,]{Shchukina2001}, and Na I Doublet 5890\, \text{\r{A}} and 5896\,\text{\r{A}}\citep[formed between 500-1000 km]{Leenaarts2010}). The target spectral lines are selected due to a difference of several hundred kilometers in their formation heights, albeit still being formed within the lower solar atmosphere (photosphere and the lower chromosphere) and are observed with several ground-based facilities, Hinode/SOT, and SOHO/GOLF which allows us to probe the photosphere up to the temperature minimum.
\begin{figure}
    \centering
    \includegraphics[width=\textwidth]{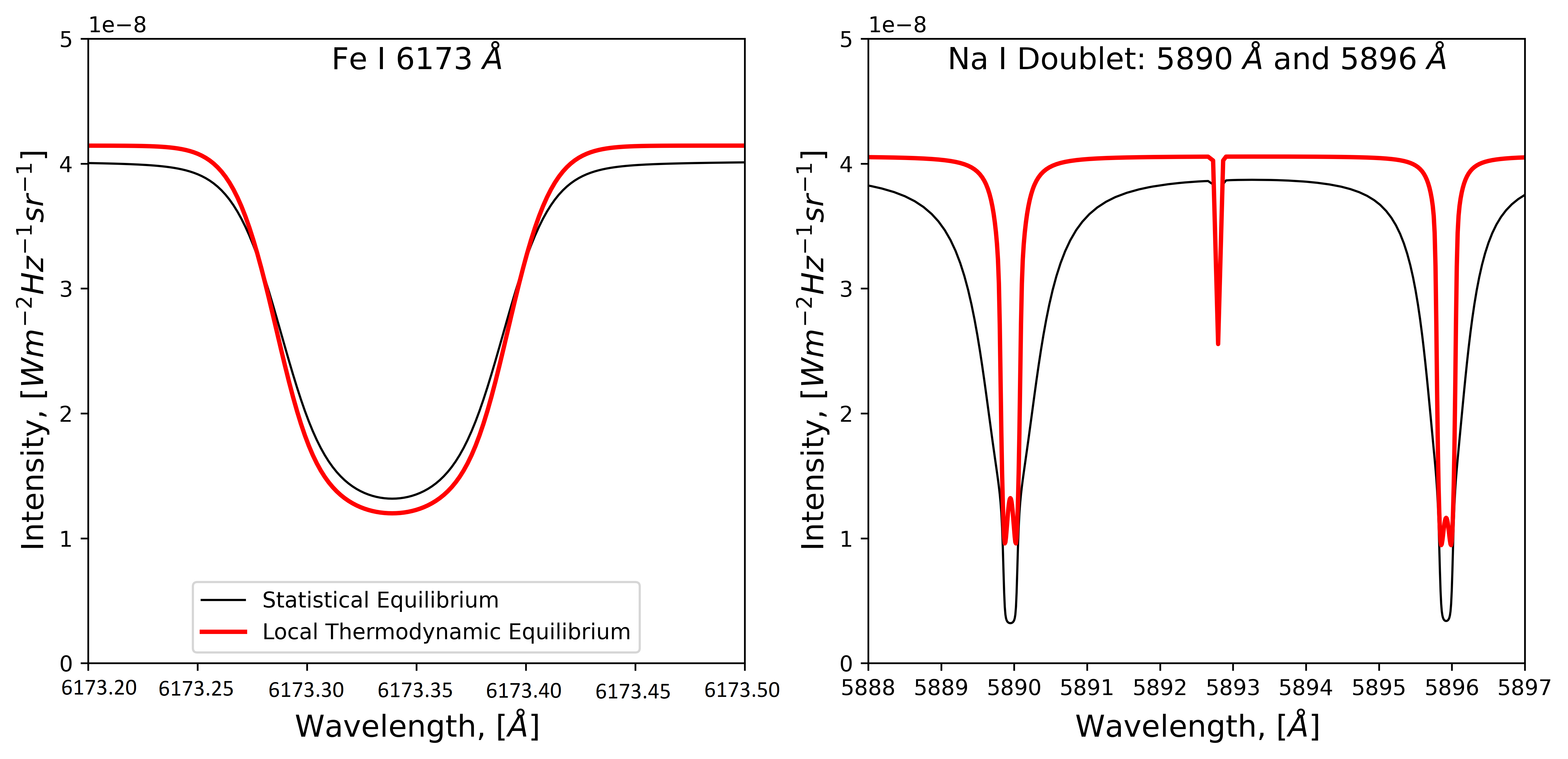}
    \caption{Fe I 6173\, \AA{} and Na I Doublet, 5890\, \AA{} and 5896\, \AA{} spectral line profiles, respectively, synthesized using the RH1.5D with a 1D FAL-C atmosphere model in local thermodynamic equilibrium (red) and statistical equilibrium (black).}
    \label{fig:FALC_Comp}
\end{figure}
The spectral line profiles of Fe\,I and Na\,I doublet computed using LTE and statistical equilibrium, herafter NLTE (non-local thermodynamic equilibrium) approximations and are compared in Figure~\ref{fig:FALC_Comp} panels (a) and (b), respectively. 

First, we note the difference in spectral line profile shapes between the equilibrium assumptions, especially evident for the Na\,I doublet (which shows a prominent emission feature in the line core in LTE approximation which becomes absent in NLTE, as well as much wider line wings in NLTE). Therefore, for the purposes of this work, the utilization of the more complex statistical equilibrium assumption is necessary. Second, we also need to configure computations of free electrons. Within the RH code, three options can be used to compute and compare free electron densities. The calculations can be set to: (1) compute the LTE solution for electrons if not provided by the simulation input itself not change it during NLTE iterations; (2) recompute the electron densities just once, given the updated NLTE atomic populations after the first iteration; and (3) recompute the electron densities continuously during the calculations. Although not shown here, one iteration for the Saha equation is sufficient for reproducing the spectral lines of interest reliably, up to the point of not causing any noticeable differences in the line profile shapes. We also note that continuous calculations of the Saha equation reduce the efficiency of the computations by a factor of two and increase the number of cases within the 3D atmosphere cube where the RH1.5D iterative solver does not converge. Third, we explore the computations of spectral lines of interest in NLTE with the electron populations solved once, but with the inclusion of different species such as Calcium and Helium in NLTE as well. We use solar abundances referenced in \citet{solar_abundance}. Although we included He and Ca in NLTE for the computations, we note here that adding these species in NLTE did not lead to visible changes in the considered line profiles.

The RH1.5D radiative transfer code utilizes the plane-parallel approximation to the solar atmosphere. In case of high horizontal spatial resolution (12.5\,km for the considered simulations), this choice requires justification with respect to the full 3D radiative transfer treatment. The comparisons between 1D and 3D spectral have been previously documented. \citet{Holzreuter2013} explicitly investigated the effects on line formation for Fe I lines utilizing 1D plane parallel and 3D, and \citet{Leenaarts2010} investigated similar effects but for the Na I Doublet. While pointing to the discrepancies in high-resolution behavior, the investigations demonstrated that the spatially averaged synthetic line profiles show great agreement between 1D and 3D NLTE radiative transfer. Our investigation focuses on vertically propagating acoustic waves, with most analysis conducted for the scales of about 1\,Mm later discussed in Section \ref{sec:Analysis}. These scales are comparable to the height of the atmosphere in the considered models (about 1\,Mm) and are significantly higher than the characteristic vertical scale of the pressure scale height (about 115\,km). Thus, we expect the 3D effects to be at least partially mitigated by the spatial averaging. Beyond spatial scales, both \citet{Leenaarts2010} and \citet{Holzreuter2013} utilize the line core of both spectral lines for their comparison. In this investigation, we consider the line wings of both spectral lines for computing the Doppler velocities (see Section \ref{sec:Analysis}) which form lower in the solar atmosphere than the core, in the environment closer to the local thermodynamic equilibrium.Additionally, the StellarBox simulation itself accounts for 3D radiative transfer through ray tracing \citep[for more information, see][]{Kitiashvili2015, Wray2015}. Given the arguments above and the high computational costs associated with the 3D treatment, we therefore proceed here with RH1.5D. However, we note that the effects of 3D radiative transfer in application to this work would benefit from further investigation in the later efforts.

\subsection{Application to StellarBox Simulations} \label{sec:Main_Model}

Upon determining the optimal computational settings for RH1.5D on the FALC quiet-Sun atmosphere model, we apply the radiative transfer calculations to realistic 3D radiative hydrodynamic simulations of the quiet Sun by the StellarBox code. The StellarBox code has been extensively applied for modeling the magnetoconvection, photospheric, chromospheric, and coronal phenomena \citep[e.g.,][]{Jacoutot08a,Kitiashvili2012b,Kitiashvili2012,Kitiashvili19a,Sadykov2021}, including the recent interpretations of the Helioseismic and Magnetic Imager onboard the Solar Dynamic Observatory \citep[SDO/HMI,]{Couvidat2012, Scherrer2012} observables \citep{Kitiashvili2015} and the studies of the acoustic oscillations using Fe\,I\,6173\,\text{\r{A}} line \citep{Waidele2023}. Here, we are utilizing the same simulation run as considered in \citet{Kitiashvili2015} and \citet{Waidele2023}, and provide only a brief description of it. The computational domain of this run has a size of 6.4\,Mm$\times$6.4\,Mm$\times$5.2\,Mm, which includes 1\,Mm of the atmosphere covering the solar photosphere and the temperature minimum regions. The horizontal grid resolution is 12.5\,km, which is higher than the resolution of the currently available state-of-the-art solar observations, and the vertical resolution varies with height but is comparable to the horizontal resolution in the solar atmosphere. For the purpose of this study, we consider 120 datacubes with 30-second cadence covering 1 hour of solar time (or about 12 periods of the characteristic 5-minute solar oscillations). For each datacube, we utilize the total hydrogen number density (recomputed from the plasma density by assuming hydrogen abundance following \citet{solar_abundance}), temperature, vertical velocity, and the height scale, to feed into the RH1.5D code.

We synthesize five spectral lines, Fe I $6713\,\text{\r{A}}$, $6301\, \text{\r{A}}$, and $6302\, \text{\r{A}}$  and Na I Doublet, 5890\, \text{\r{A}} and 5896\, \text{\r{A}} for each considered datacube. The line synthesis is performed for the disk center viewpoint under the plane-parallel atmosphere approximation (i.e., individually for each vertical column of the simulation). Since air wavelengths are automatically calculated by the RH1.5D radiative transfer code, we employ the air to vacuum conversion method following \cite{Airwlen_Website}, to properly calibrate with respect to the rest wavelength in vacuum. We found that about 0.3\% of pixels/columns per datacube were experiencing convergence problems related to the iteration-based (preconditioning) algorithm nature implemented in the RH1.5D code. We cover these columns using a bilinear spatial interpolation for each wavelength. Since we are primarily focusing on the domain-average properties, we do not expect this procedure to affect our results.

Since the Na I doublet line forms at a wide range of heights from the lower photosphere up to $\sim$1\,Mm \citep{Leenaarts2010}, validation is necessary to determine if the considered StellarBox atmosphere is sufficient for capturing Na\,I Doppler shifts reliably. To validate the derived Doppler velocities, we perform two tests. First, we consider the first simulation datacube used in this study, remove the upper 250\,km portion of the atmosphere, and synthesize Fe\,I and Na\,I line profiles. Second, we consider one datacube of an extended radiative hydrodynamic StellarBox model with a 1.5\,Mm atmospheric height (with other parameters of the model, such as its spatial resolution, being comparable to the considered run). We artificially reduced the height of this atmosphere to 1.0\,Mm and 0.75\,Mm as well and synthesized the Fe\,I and Na\,I spectra. Utilizing a model with an extended 1.5\,Mm atmosphere, we can mitigate the impact of the atmospheric layers near the upper boundary of the domain, and the associated potential numerical effects. For computation of Doppler velocities, we use the Bisector method \citep[Equation \ref{eq:dv_calc};][]{Voigt1956, Schroeter1957}:
\begin{equation}
    \delta v = \frac{\frac{\lambda_{blue} + \lambda_{red}}{2} - \lambda_{0}}{\lambda_{0}} * c,
\label{eq:dv_calc}
\end{equation}

where, $\lambda{}_{blue}$ and $\lambda{}_{red}$ denote the wavelengths where the intensity of the spectral line crosses the certain threshold along its blue and red wing, respectively. For the Fe\,I lines, we adopt the 50\% line depth threshold (i.e., the intensity midpoint between the line continuum and the smallest intensity along the line profile). For the Na\,I lines, however, we adopt the threshold closer to the line core, in order to sample higher heights in the atmosphere. Specifically, we use a threshold of 30\% towards the line continuum from the line minimum. This threshold is approximately similar to the sampling locations of the Na\,I\,5896\, \text{\r{A}} line of Solar and Heliospheric Observatory's Global Oscillations at Low Frequency experiment \citep[SOHO/GOLF,][]{Gabriel1995GOLF}. 
\begin{figure}
    \centering
    \includegraphics[width=\textwidth]
    {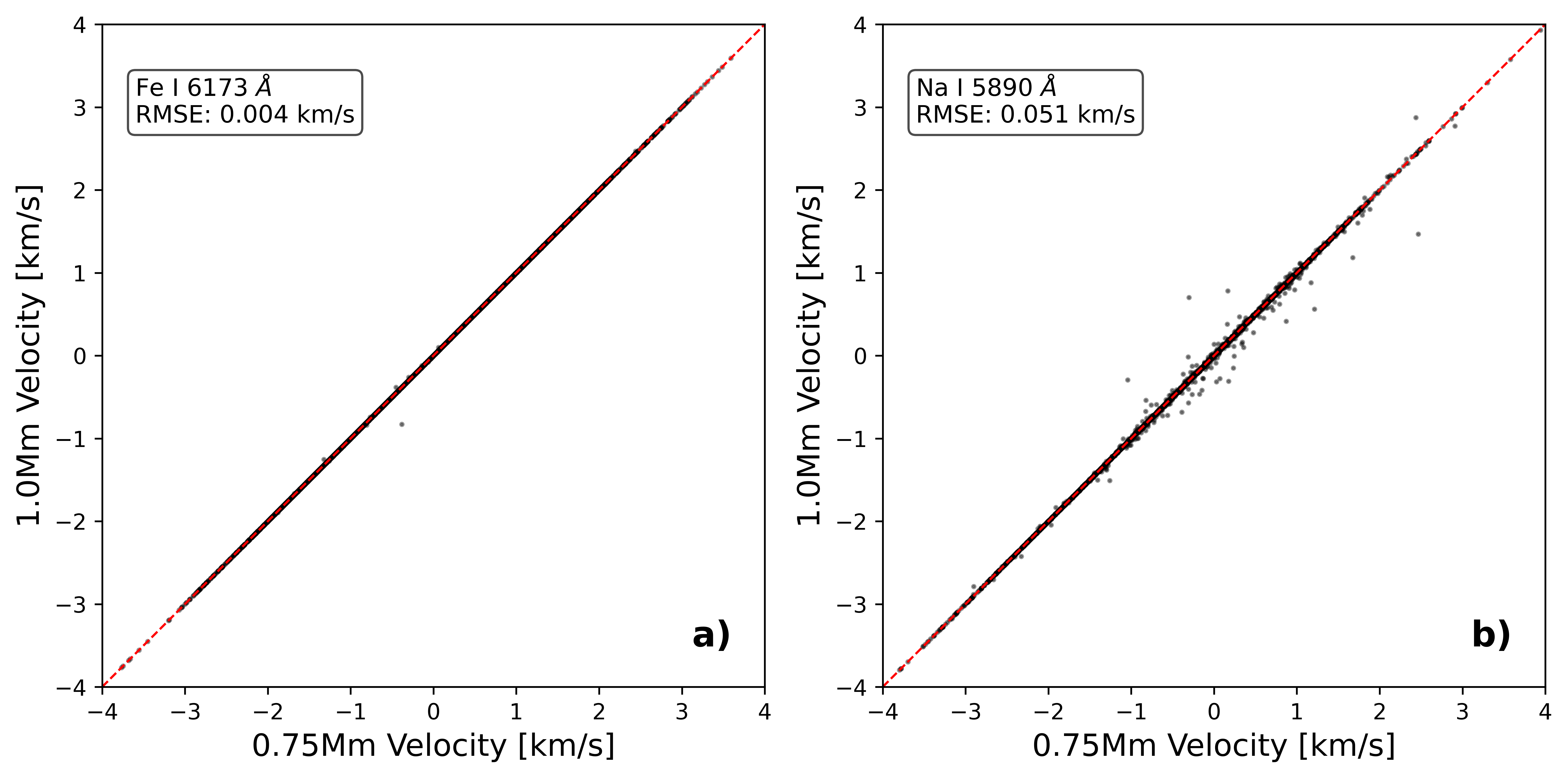}
    \includegraphics[width=\textwidth]
    {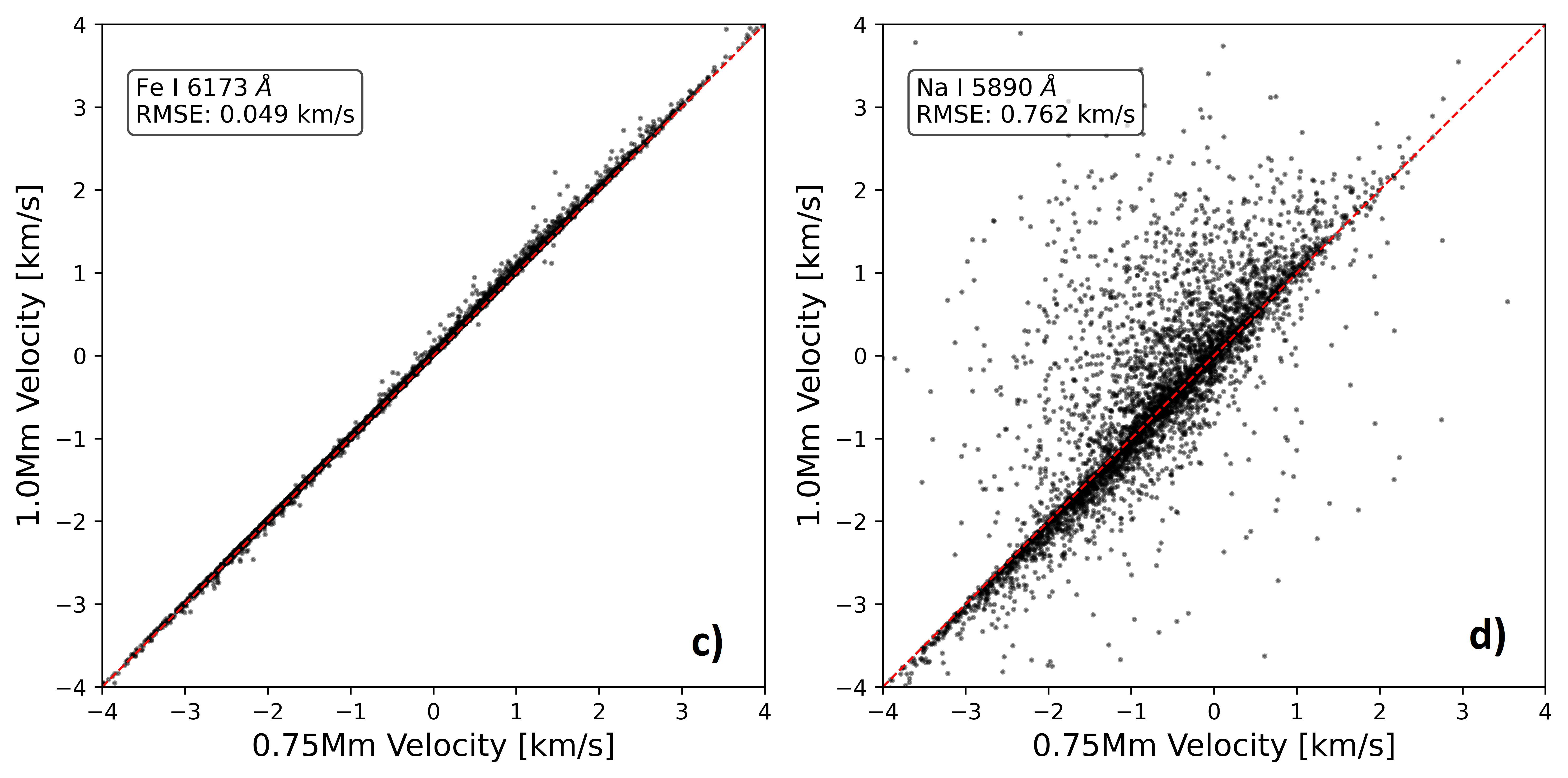}
    \caption{Fe\,I\,6173\, \text{\r{A}} (panels a,c) and Na\,I\,5890\, \text{\r{A}} (panels b,d) Doppler velocities computed and compared using the bisector method for the hydrodynamic StellarBox model with the atmospheres artificially truncated to 0.75\,Mm and 1.0\,Mm in height. The top row utilizes the 1\,Mm model atmosphere and the bottom row utilizes an extended, 1.5\,Mm atmosphere. The linear relation points to an acceptable agreement between the atmospheres of the two heights considered. The red dashed line notes the 1-to-1 agreements.}
    \label{fig:extended_test}
\end{figure}
Figure \ref{fig:extended_test} illustrates the Doppler velocities that were computed using the original 1.0\,Mm atmosphere and the 1.5\,Mm atmosphere, both truncated to 1\,Mm height and 0.75\,Mm height. There is a strong agreement for Fe\,I Doppler shifts for the 0.75\,Mm and 1\.Mm cases, and an overall good agreement for Na\,I\,5890 Doppler shifts. While some velocity spread is evident (at the level of $\sim$0.05\,km/s for Fe\,I and $\sim$0.76\,km/s for Na\,I Doppler velocities based on the root mean squared error, RMSE), it is significantly smaller with respect to the dynamic range of Doppler shift variations ($\pm$3\,km/s), and therefore the level of agreement is acceptable for further wave analysis using the considered StellarBox model with 1\,Mm atmosphere. We would like to note that the additional spread seen in the extended atmosphere, bottom row, and its absence in the 1\,Mm atmosphere, top row, is likely related to the differences between the two atmospheres and the upper boundary effects from the 1\,Mm atmosphere.

\begin{figure}
    \centering
    \includegraphics[width=\textwidth]{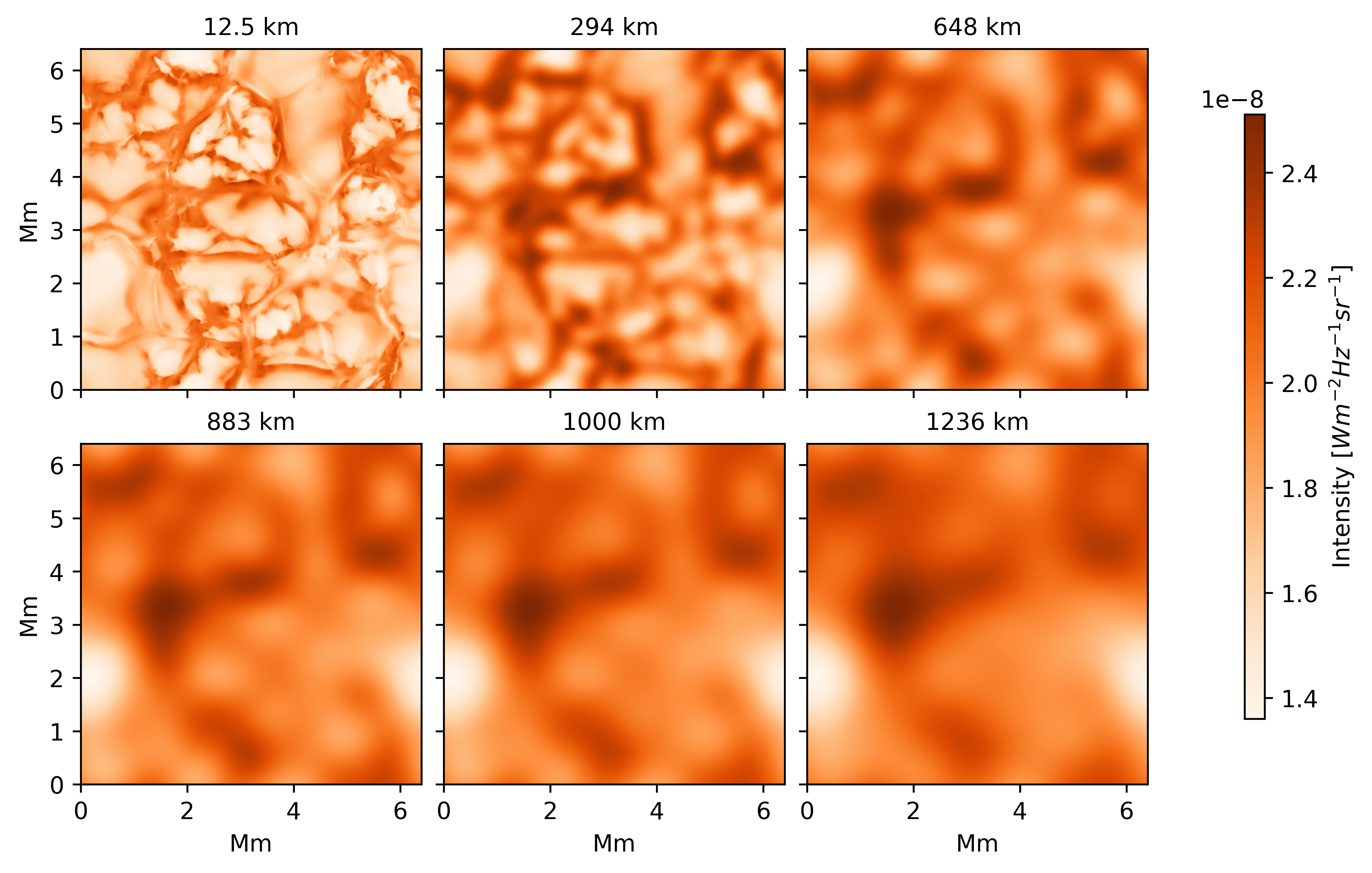}
    \caption{Snapshots of Fe\,I\,6173\, \text{\r{A}} intensity variations obtained at $\lambda =$ $6173.3\, \text{\r{A}}$ near half intensity along the blue wing for several resolutions (12.5 to 1236 km) using Gaussian filtering with the Full Width at Half Maximum (FWHM) indicated.}
    \label{fig:Ints_Maps}
\end{figure}

One of the goals of this work is to investigate how the properties of upward-propagating acoustic waves depend on the spatial resolution of spectral line observations. To model this, we smooth the intensity data using a Python SciPy \citep{2020SciPy-NMeth} library's Gaussian filter, which acts here as a proxy for the instrument point spread function (PSF), using 36 different effective Full Width Half Maxima (FWHM) ranging from 12.5\,km up to $\sim$2\,Mm. The example for the $\lambda{}$=6173.3\, \text{\r{A}} wavelength is illustrated in Figure \ref{fig:Ints_Maps}. We note here that the resolution reduction was performed for the spatial dimensions and before the computation of the line Doppler shift, modeling the actual observational process.

\section{Analysis and Interpretation of Doppler Shift Oscillations} \label{sec:Analysis}

\subsection{Cross-Spectra and Power Spectra of Fe I and Na I Doppler Velocities}

To examine the cross-spectra and phase differences of Fe\,I and Na\,I in Doppler velocity oscillations, we transform the computed Doppler time series of Doppler velocities in each simulation pixel (spatial location) into the Fourier space first, and use the following equation:
\begin{equation}
    \overline{[v_{D_{Fe}}]} * [v_{D_{Na}}] = Ae^{i(\phi_{Na} - \phi_{Fe})}.
\label{eq:fourier_trans}
\end{equation}
Here, $\overline{[v_{D_{Fe}}]}$ is the complex conjugate of the Fourier transform of the $v_{D_{Fe}}$ for one of the Fe\,I lines, $[v_{D_{Na}}]$ is the Fourier transform of the $v_{D_{Na}}$ for one of the Na\,I lines, $A$ is the cross-spectrum amplitude, $(\phi_{Na} - \phi_{Fe})$ is the phase difference of oscillations. We perform the 1D temporal Fourier transform for each line in the considered Fe\,I and Na\,I spectral line pair in every pixel, obtain the cross-spectrum amplitude and a phase difference, and then take the spatial average across the computational domain. The uncertainties of the spatial average values are estimated using the following procedure:

\begin{gather}
    \sigma{}_{ave} = \dfrac{\sigma{}_i}{\sqrt{N}}, \\
    N = \dfrac{\textrm{Domain Area}}{\pi(\Delta{}_{gran}^2 + \Delta{}_{res}^2)/4}.
\label{eq:uncertainties}
\end{gather}
Here, $\sigma{}_{i}$ is a spatial uncertainty of the averaged quantity, $N$ is the number of independent spatial regions within the domain, $\Delta{}_{gran}$ is the characteristic size of the granulation scales assumed here to be 1\,Mm, and $\Delta{}_{res}$ is the spatial resolution.

\begin{figure}
    \centering
    \includegraphics[width=0.9\textwidth]{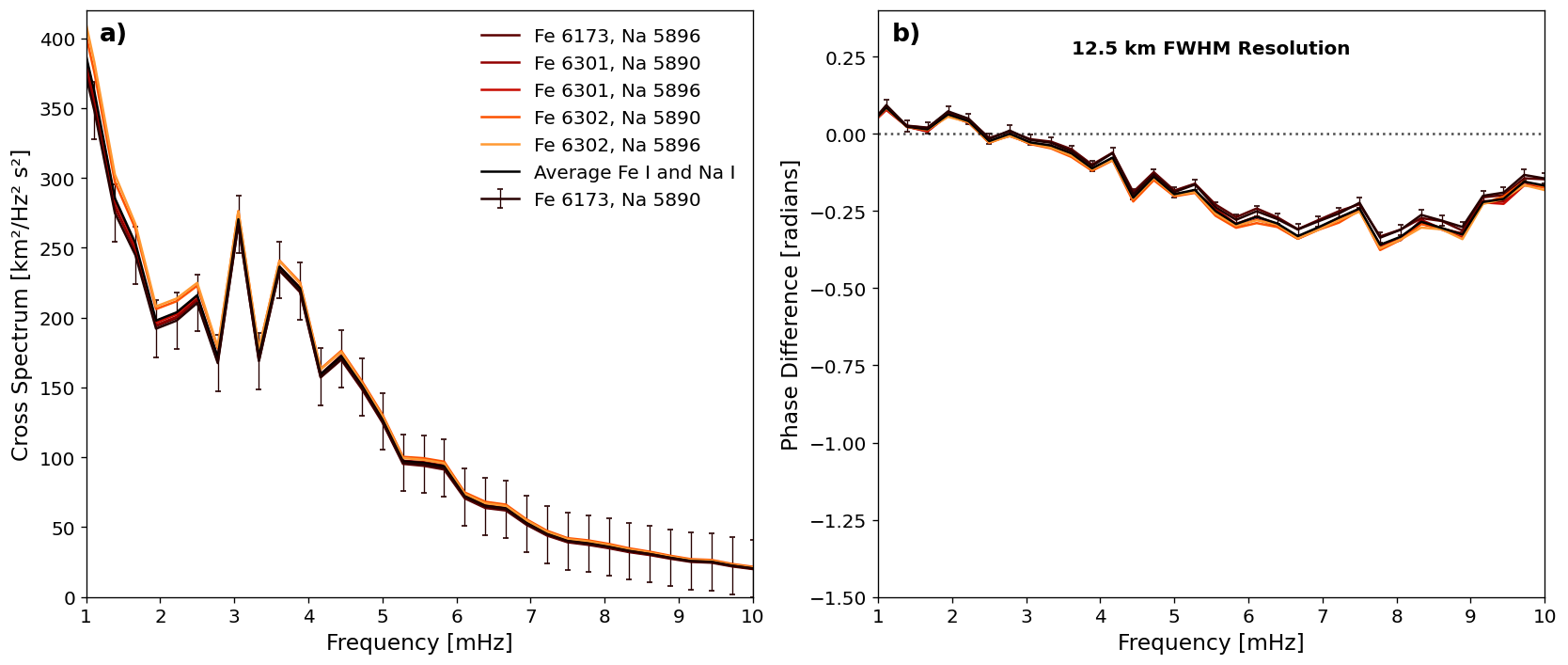}
    \includegraphics[width=0.9\textwidth]{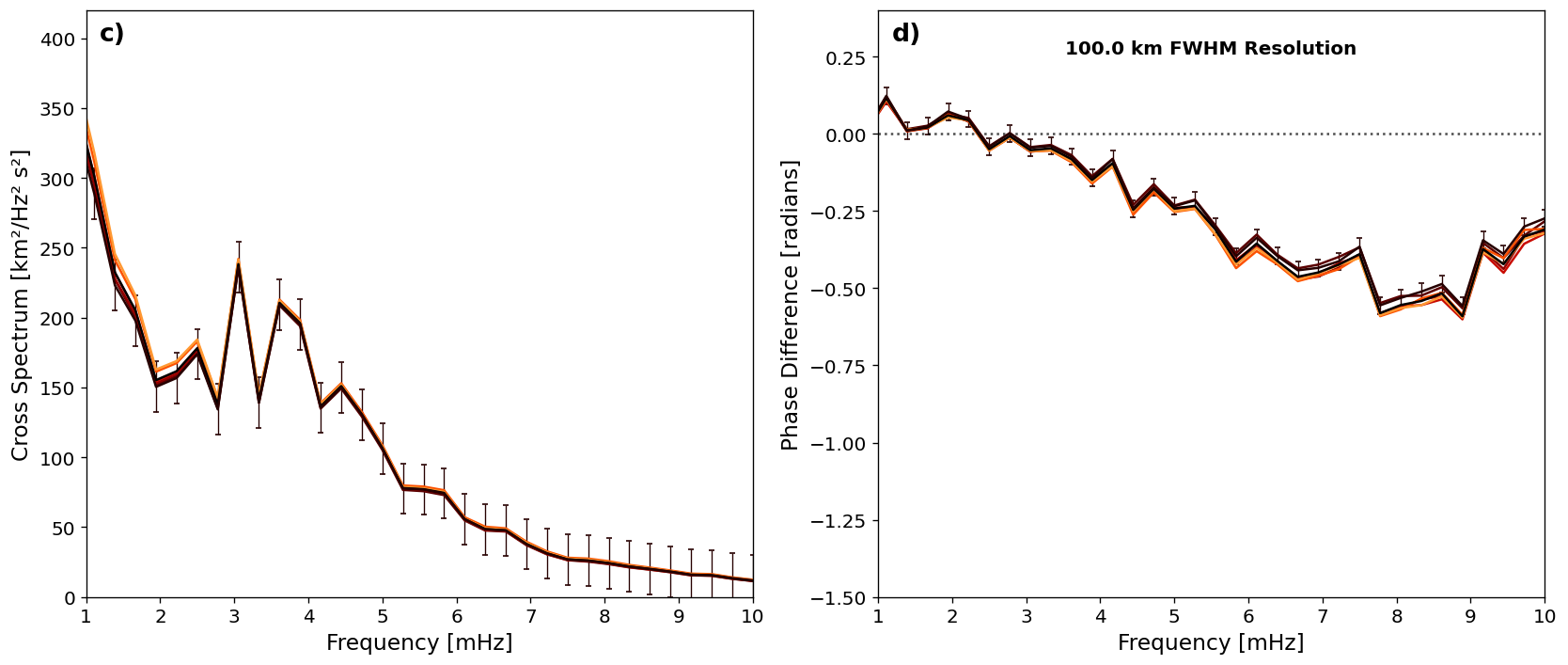}
    \includegraphics[width=0.9\textwidth]{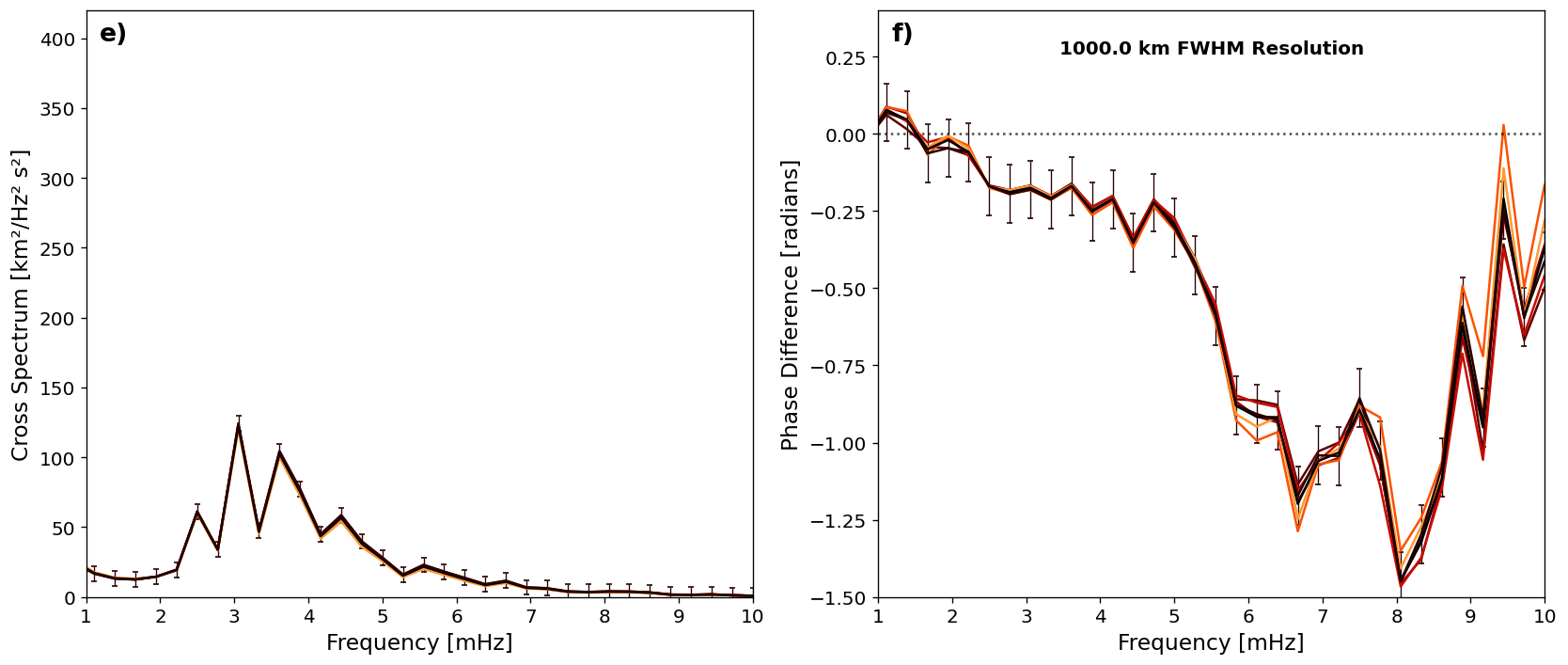}
    \caption{Doppler Cross-spectra (panels a,c,e) and phase differences (panels b,d,f) for combinations of Fe I $6173\, \text{\r{A}}$, $6301\, \text{\r{A}}$, and $6302\, \text{\r{A}}$ with Na I $5890\, \text{\r{A}}$ and $5896\, \text{\r{A}}$. Color denotes the various spectral combinations. The spatial resolutions in terms of FWHM are 12.5\,km (panels a and b), 100\,km (panels c and d), and 1000\,km (panels e and f). Both the cross-spectra and phase differences remain qualitatively similar across spectral combinations. While the uncertainties are presented as vertical bars only for the Fe I $6173\,\text{\r{A}}$ and Na I $5890\, \text{\r{A}}$ pair, we note that these are approximately similar for every considered pair.}
    \label{fig:Combined_profiles}
\end{figure}

The cross-spectra and phase difference of various combinations of Fe I and Na I spectral lines considered in this work are shown in Figure \ref{fig:Combined_profiles}. Although not shown here, we repeated the analysis using individual and paired Fe I Doppler velocities with the average Na I Doublet lines which yielded consistent results. Propagating acoustic waves and atmospheric gravity waves are evident in all panels of Figure \ref{fig:Combined_profiles}, regardless of the spectral line combination; however, it is clear that both the cross-spectra and phase differences demonstrate the resolution dependence with respect to the signal strength. The results for the combinations of Fe I and Na I are analogous to each other, and therefore we further share overall trends in this section using only the combination of Fe I 6173 and Na I 5890 spectral line Doppler shifts. We also note that, since the uncertainties are approximately similar for every pair, these are indicated for aforementioned pair only in order not to over-complicate the illustration.

\begin{figure}
    \centering
    \includegraphics[width=\textwidth]{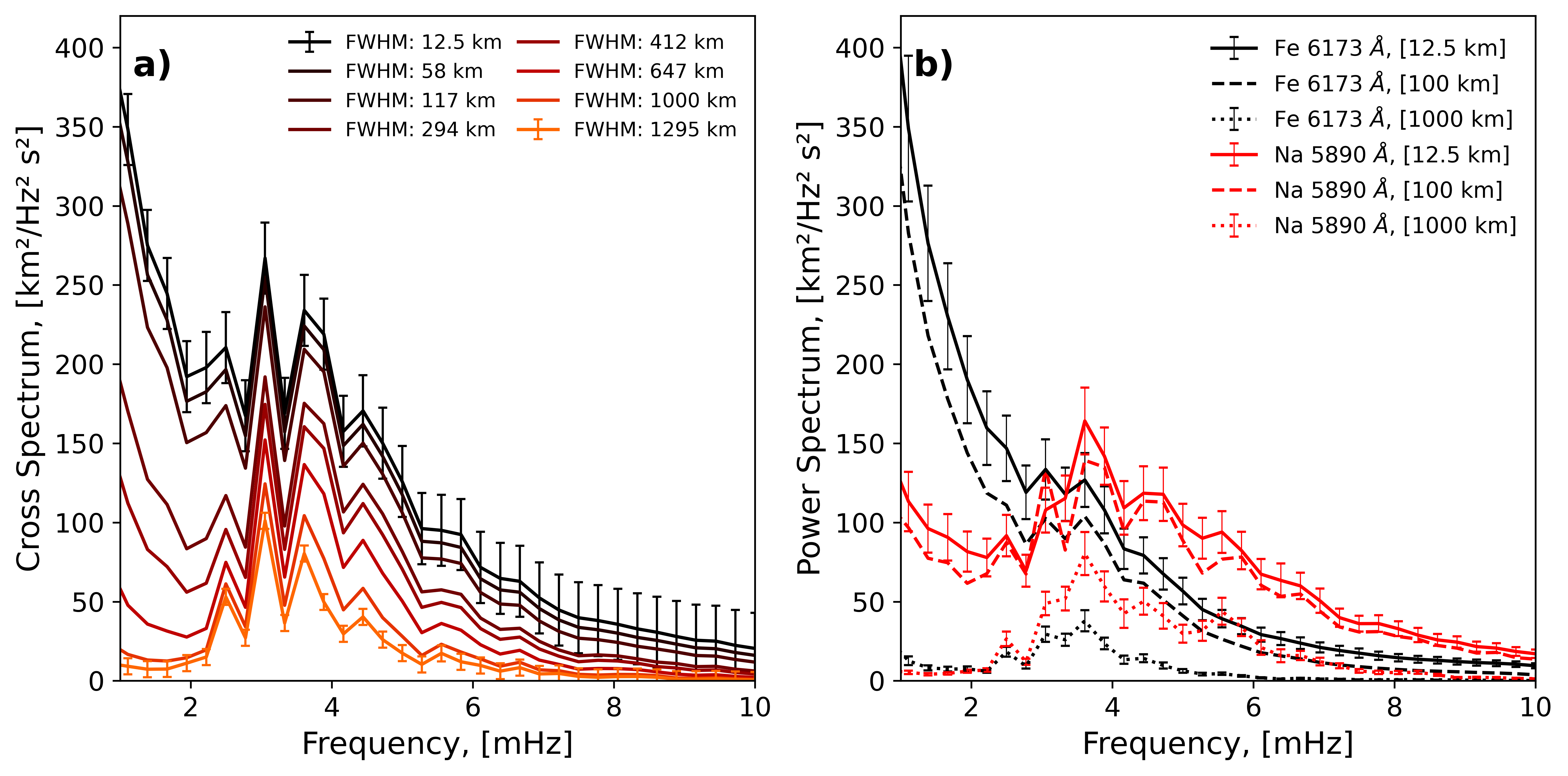}
    \caption{Panel (a): Cross-spectra of Fe I 6173\, \text{\r{A}} and Na I 5890\, \text{\r{A}} Doppler velocities for different spatial resolutions, from 12.5\,km (black) to 1295\,km (orange). All resolutions show a notable cross-spectrum signal for Doppler velocities of these lines between 2\, mHz and 6\, mHz. Panel (b): Average power spectrum for Fe I (black) and Na I (red) Doppler shifts across several resolutions, indicated by different line styles (12.5\,km: solid line, 100\,km: dashed line, 1000\,km: dotted line). The uncertainties in panel (a) are presented only for the higher and lower resolutions considered in order not to overload the illustration.}
    \label{fig:CS_Power}
\end{figure}

Figure~\ref{fig:CS_Power} illustrates the cross-spectra and the power spectra of Fe I 6173 and Na I 5890 spectral line Doppler shifts (panels a and b, respectively) at different spatial resolutions. We note here that, although we lowered the spatial resolution with the Gaussian smoothing filter (applied on the spectra prior to Doppler velocity computations), we still can compute the Doppler velocities for each pixel with the original 12.5\,km spatial step. It is evident that the cross-spectrum signatures of acoustic waves in the $2$\,mHz~---$~6$\,mHz range become more prominent with respect to the background at lower resolutions (Figure~\ref{fig:CS_Power}a).

The same behavior is observed with respect to the power spectra of the Fe\,I\,6173 and Na\,I line Doppler velocities (Figure~\ref{fig:CS_Power}b). The figure highlights an interesting dependence of the Doppler velocity power spectrum on the spatial resolution. At high resolution, Doppler oscillations of the Na\,I spectral line below 3\,mHz carry less Doppler velocity power than the oscillations at the Fe\,I Doppler velocities. The oscillation power becomes comparable for the frequencies $\gtrsim$3\,mHz. Given that the Na\,I line forms higher than Fe\,I line, in the lower density environment, the high-resolution picture indicates the potential dampening of the waves: the power of Doppler velocities should increase to compensate for the lower density in order to maintain the same kinetic energy, but it does not increase. However, the situation changes when the lower resolution is considered. It is visible that, while the power spectrum of Na\,I and Fe\,I are comparable in their magnitudes in high resolution (12.5\,km case) in the 2\,mHz~---~6\,mHz range, the Na\,I Doppler velocity power spectrum is stronger with respect to Fe\,I one at low resolution (1000\,km case). \citet{Finsterle2004} also observed a greater amount of acoustic power derived via Doppler velocities residing in the upper photosphere (i.e. in the Na\,I formation layers) with respect to the lower layers (i.e. in the K formation layers). We can note that the power excess for Na\,I Doppler velocities continues up to $\sim$10\,mHz. To understand how the actual kinetic energies scale with height and frequencies, one ideally has to include the effect of the varying densities, which is carried out to an extent later in this work.

\subsection{Phase-shifts in Fe I and Na I Doppler Velocity Oscillations}\label{sec:phase_shifts}

Phase-shifts caused by acoustic and atmospheric gravity waves that propagate through the lower solar atmosphere have been studied in detail via simulations and observations \citep[e.g.,][]{Straus2008, Jefferies2019, Zhao2022, Vesa2023, Waidele2023}. Analyzing phase-shifts of Doppler velocity oscillations of spectral lines formed at different heights can provide valuable insights into properties of wave propagation in the atmosphere, their interactions with the surrounding plasma, and their dissipation.

\begin{figure}
    \centering
    \includegraphics[width=\textwidth]{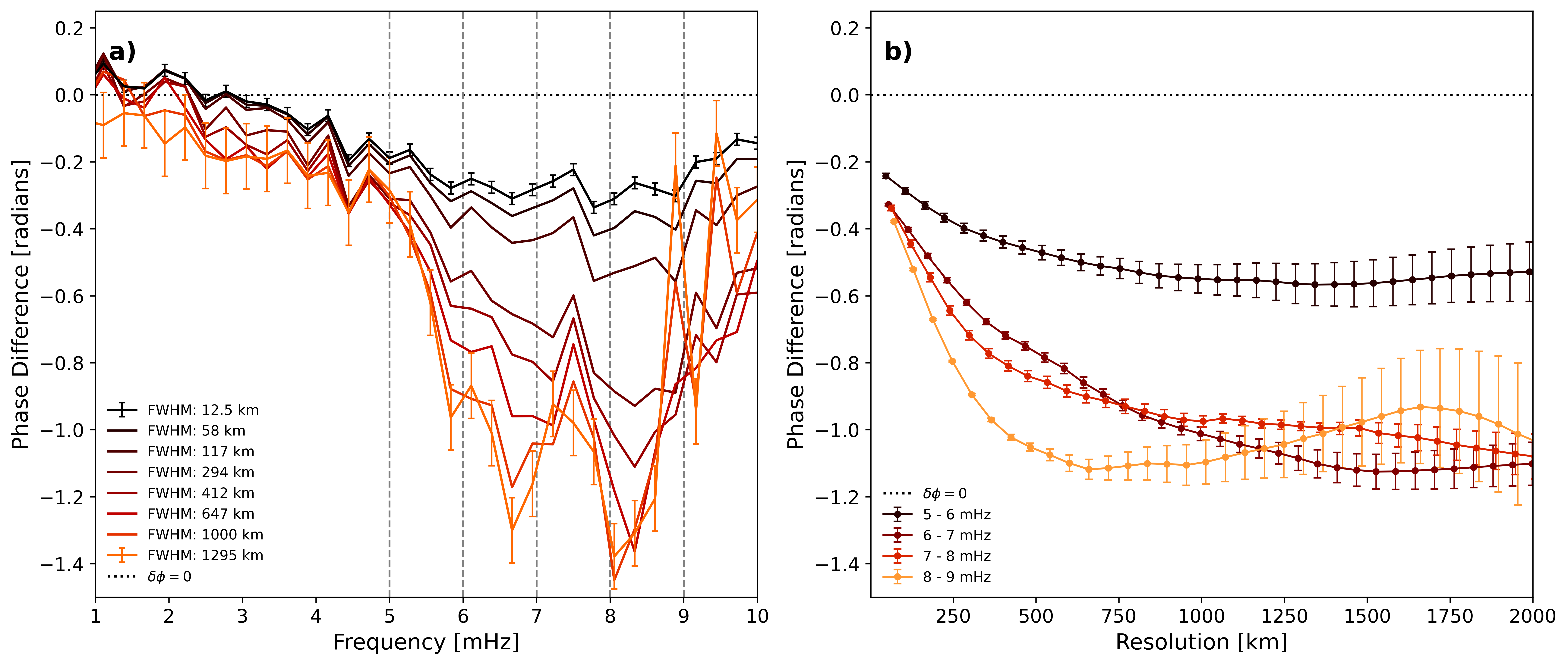}
    \caption{Panel (a): Spatially-averaged phase difference of the Fe I 6173\, \text{\r{A}} and Na I 5890\, \text{\r{A}} Doppler velocity oscillations as a function of frequency and spatial resolution, from 12.5\,km (black) to 1295\,km (orange). Panel (b): average phase difference for varying frequency ranges (5 - 6\, mHz, 6 - 7\, mHz, 7 - 8\, mHz, 8 - 9\, mHz) as a function of the spatial resolution. The error bars correspond to the uncertainties due to spatial variations of the phase difference. The uncertainties are presented as vertical bars.}
    \label{fig:phase}
\end{figure}

In this work, we focus primarily on diagnosing radially-propagating acoustic waves evident in the simulations at $\gtrsim2.5$\,mHz. The phase-shifts of the Fe\,I and Na\,I Doppler velocities as functions of frequency are displayed in Figure~\ref{fig:phase}a. Since Fe\,I\,6173\,{\AA} spectral line forms deeper, on average, than the Na\,I\,5890\,{\AA} spectral line, its Doppler velocities should be perturbed by upward-propagating acoustic waves first. For our analysis, our configuration corresponds to a negative phase shift (i.e., the delayed response) of Na\,I Doppler velocities with respect to the Fe\,I Doppler velocities if following Eq.~\ref{eq:fourier_trans}. We note here that at high resolution, some of the frequencies in the $\lesssim2.5$ mHz range exhibit a positive phase shift, potentially indicating the presence of atmospheric gravity waves \citep{Vesa2023,Vesa2025} or a reflection and back-propagation of the acoustic waves from the upper boundary of a computational domain. We expect that the waves in frequencies below the acoustic cutoff frequency ($\nu{}_{c}\approx{}5.0$\,mHz) will be partially suppressed because of the evanescent nature of the upward-propagating component (nevertheless, we see them mostly producing the negative phase-shifts here). Conversely, the waves at the frequencies above the acoustic cutoff are propagating upward freely and should result in a negative phase shift. In both scenarios, the waves can experience dissipation or other effects.

Figure~\ref{fig:phase}a illustrates that the phase shift between the Doppler velocity oscillations of Na\,I and Fe\,I decreases (but with the increase of the absolute value) with frequency for all considered spatial resolutions up to $\nu{}\sim8\,mHz$. The decreased behavior is expected, as the waves of higher frequency will accumulate a larger phase difference over the same propagation time and distance. However, interestingly, there are some changes in the phase difference behavior with respect to frequency and spatial resolution. To study the resolution effect in more detail, we isolated the phase-shifts at the frequency ranges of 5-6\,mHz, 6-7\,mHz, 7-8\,mHz, 8-9\,mHz and presented it in Figure~\ref{fig:phase}b. We observe that the negative phase shift between the Na\,I and Fe\,I Doppler velocities stabilizes once approaching certain resolutions dependent upon the frequency range, except for the 7-8\,mHz bandwidth. For example, the average phase shift stabilizes around $\sim$1500\,km for the 6-7\,mHz range and around $\sim$1000\,km for the 5-6\,mHz ranges whereas the phase shift stabilizes around $\sim$700\,km for the 8-9\,mhz range (Figure \ref{fig:phase}b). While the phase difference stabilization spatial scales are approximate, the scales seem to generally depend on the considered frequency bandwidth.

\begin{figure*}
    \includegraphics[width=\textwidth]{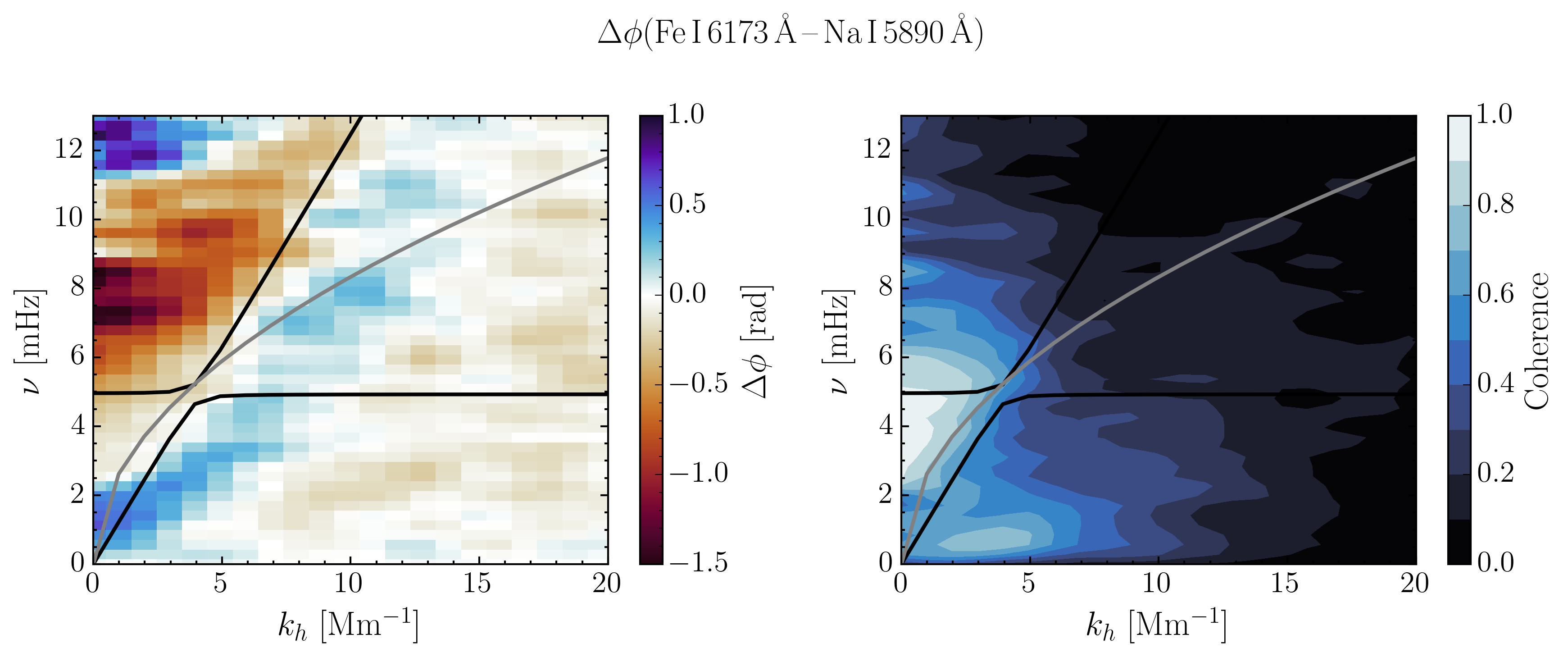}
    \caption{The left and right figures show the azimuthally averaged and smoothed phase difference and coherence, respectively, between Fe I\,6173 \text{\r{A}} and Na I\,5890 \text{\r{A}} with respect to frequency and horizontal wavenumber. Limiting curves derived from a local dispersion equation separate the propagating wave regimes from the evanescent ones. Propagating acoustic waves occupy the upper-left boundary, while evanescent acoustic waves appear in the central region below the acoustic cutoff frequency. The gray curve represents the f-mode.}
    \label{fig:ResMap_WaveNum}
    \vspace{-2mm}
\end{figure*}

Overall, the phase stabilization scales for the upward-propagating acoustic waves may be subject to the dispersion relations of the stratified atmosphere and do not necessarily point to the characteristic scale of the wave drivers or the waves themselves \citep{Souffrin1966}. Motivated by this, we also compute the azimuthally averaged phase difference and coherence spectrum (cross-spectrum normalized to the square root of the product of power spectra) of Fe\,I\,6173\, \text{\r{A}} and Na\,I\,5890\, \text{\r{A}} spectral lines as a function of the horizontal wavenumber, $k_{h}=\sqrt{k_x^2 + k_y^2}$, and frequency, $\nu$. The results are illustrated in Figure \ref{fig:ResMap_WaveNum}. The left panel depicts the phase difference between Fe\,I and Na\,I with limiting curves for the acoustic-gravity wave spectrum derived from a local dispersion equation \citep{Souffrin1966}. Propagating acoustic waves are located in the upper left corner of the left panel at high frequencies and small horizontal wavenumbers, while evanescent acoustic waves are located in the central region below the acoustic cutoff frequency ($\nu_{ac}\sim$5.0\,mHz). Overall, our synthesized results reproduce the observed acoustic-gravity wave spectrum seen in both quiet Sun regions, similar to \citet{Vesa2023, Vesa2025} line pairs Fe\,I\,6173\, \text{\r{A}} and K\,I\,7699\, \text{\r{A}} or Fe\,I\,7090\, \text{\r{A}} and K\,I\,7699\, \text{\r{A}}. We note that the acoustic and atmospheric gravity waves are captured despite the limitations imposed by the computational domain size (6.4\,Mm width does not permit capturing the low-$k_{h}$ acoustic branch) and temporal duration of 1\,hour considered in this work. The right panel of Figure~\ref{fig:ResMap_WaveNum} displays the coherence of Doppler velocity oscillations of two lines (defined as their cross-spectrum normalized to the square root of the product of their power spectra). We detect strong coherence signals (visible as white blobs) in the $\nu\leq$7\,mHz and $k_{h}\leq$8\,Mm$^{-1}$ corresponding to both the evanescent and propagating acoustic waves, as well as atmospheric gravity waves, in a qualitative agreement with \citet{Vesa2023}. We note here that Doppler shifts for each Fe\,I and Na\,I spectral line combination exhibit similar behavior. The trends of the coherence significantly decreasing for $\nu\geq$7\,mHz or $k_{h}\geq$10\,Mm$^{-1}$, as well as the higher $k_{h}$ threshold for the transition from freely-propagating to evanescent high-frequency acoustic waves, are in agreement with the results of the spatially-averaged analysis.

In order to interpret the modeled phase differences and offer deeper insight into the diagnostics of the dynamic processes in the solar atmosphere using spectral line Doppler velocities, we attempt to estimate the height difference between the layers represented by Fe\,I and Na\,I Doppler shifts. As was noted above, for three of the considered frequency bandwidths, 5-6\,mHz, 6-7\,mHz, and 8-9\,mHz. We note here though that 5-6\,mHz bandwidth is very close to the acoustic cutoff frequency of $\nu{}_{ac}\approx{}5.0$\,mHz estimated later in the text, and 8-9\,mHz corresponds to the frequencies where the phase differences experience a `turnover' (starts to decrease with the increase of $\nu$). Therefore, we decided to focus our analysis on the 6-7\,mHz band phase-shifts. To estimate the height difference from this phase-shift, one can assume a simplistic, isothermal model of the solar atmosphere and connect the phase difference to the height difference following \citet{Jefferies2019}:
\begin{equation}
    \delta h = \frac{\delta \phi \cdot C_{s}}{(2 \pi \cdot \nu)* \sqrt{1- (\frac{\nu_{c}}{\nu})^2}}.
\label{eq:h_diff}
\end{equation}
Here, $\delta h$ is the height difference to be retrieved from the observed phase difference, $\delta \phi$ is the phase difference of spectral line Doppler velocity oscillations, $C_{s}$ is the local sound speed, and $\nu$ is the considered frequency. We compute the average local sound speed $C_{s}$ using the following equation:
\begin{equation}
    C_{s} = \sqrt{\gamma \frac{RT}{m}}.
\label{eq:sound_speed}
\end{equation}
Here, we used the following assumptions: approximate local temperature, T, being $\sim$4852\,K and corresponding to the average temperature of the heights representing Fe\,I and Na\,I lines (estimated later in the text based on the correlation of line Doppler velocities and the vertical velocities in the atmosphere), adiabatic index $\gamma = 5/3$, $R = 8.31\, \text{J}/\text{mol}\cdot{}\text{K}$, and molar mass of the solar plasma, $m = 0.00128\,\text{g}/\text{mol}$ based on the abundances in \citet{solar_abundance}. The estimated speed of sound is $C_{s}\approx 7.25\,$\.km/s by using Eq.~\ref{eq:sound_speed}. In addition to the speed of sound, we compute the pressure scale height, $H_{p} = C_{s}^2/\gamma{}g\approx{}115$\,km, and acoustic cutoff frequency, $\nu_{ac}=C_{s}/4\pi{}H_{p}\approx{}5.0$\,mHz, both to be used later in the paper. We note here that, while these estimates are approximate, the consideration of the detailed atmospheric structure does not change the conclusions of this work.

It is important to recognize that the height difference provided by this equation does not necessarily correspond to the formation height difference of the spectral lines directly: the formation height varies across the spectral line profiles themselves (is wavelength-dependent) and is influenced by local atmospheric conditions. Although we compute the phase shift at each pixel and for each frequency for the Fe\,I and Na\,I line profile Doppler shifts, we ultimately average these measurements across the full domain. Using this method and the average phase shift in the range of 6-7\,mHz, we determine an average height difference between the heights represented by the Fe I\,line and the Na\,I line (according to their Doppler shifts) to be $\delta{}h\approx$285$\pm$12\,km.

\begin{table}[ht]
\centering
    \begin{tabular}{|c|c|c|c|c|}
    \hline
     Line pair(s) & $\delta \phi$ at 1000 km resolution & Average $\delta{}h$, km \\
     \hline
     Fe 6173 \text{\r{A}} - Na 5890 \text{\r{A}} & -1.01 $\pm$ 0.02 & 285  $\pm$ 12\\
     Fe 6173 \text{\r{A}} - Na 5896 \text{\r{A}} & -1.03 $\pm$ 0.02 & 290 $\pm$ 11\\
     \hline
     Fe 6301 \text{\r{A}} - Na 5890 \text{\r{A}} & -1.08 $\pm$ 0.03 & 306 $\pm$ 17\\
     Fe 6301 \text{\r{A}} - Na 5896 \text{\r{A}} & -0.98 $\pm$ 0.02 & 275 $\pm$ 11\\
     \hline
     Fe 6302 \text{\r{A}} - Na 5890 \text{\r{A}} & -0.99 $\pm$ 0.02 & 279 $\pm$ 11\\
     Fe 6302 \text{\r{A}} - Na 5896 \text{\r{A}} & -1.04 $\pm$ 0.03 & 295 $\pm$ 16\\
     \hline
    \end{tabular}
        \caption{The average phase difference and related formation height difference derived from the Doppler shifts of each considered spectral line pair at 1000\,km spatial resolution.}
    \label{tab:phi_height}
\end{table}

Different combinations of spectral lines result in approximately the same phase differences of their Doppler velocity oscillations and, correspondingly, provide approximately the same (within the spatial uncertainty) estimate of the height differences. See Table \ref{tab:phi_height} for details. However, it remains uncertain whether these phase-shifts and height differences are in agreement with any actual physical properties of the atmosphere. We address this question in the Subsection~\ref{sec:plasma-velocities}.

Although we perform the summation over the full domain at every resolution, each cross-spectrum and, correspondingly, each phase difference, is computed from the Fe\,I and Na\,I Doppler velocities at the same horizontal pixel first and then averaged. As the resolution is degraded, we therefore potentially see more obliquely propagating waves contributing to the phase differences at high frequencies. For the wave to be captured by both spectral lines within the same resolution element, its horizontal displacement over the height separation $\delta h$, i.e., approximately $\delta h\,k_h/k_z$, must not exceed the resolution. This effectively requires:
\begin{equation}
    \frac{k_{h}}{k_{z}} \lesssim \frac{\rm{FWHM}}{\delta h}. \label{eq:dispersion}
\end{equation}
Here, FWHM is a full width at the half maximum, $\delta$h is the height difference between the atmospheric layers which the Doppler velocities of Fe\,I and Na\,I effectively sample, and $k_h$ and $k_z$ are the horizontal and vertical components of the wave vector $\vec{k}$. If we write this expression in terms of $k_{z}$, we obtain:
\begin{equation}
    k_{z} \gtrsim k_{h} \frac{\delta h}{FWHM}. \label{eq:kz_limit}
\end{equation}
The dispersion relation for acoustic waves, if neglecting buoyancy and assuming an isothermal atmosphere, can be written as follows \citep{Jefferies2019}:
\begin{equation}
    \omega^{2} = \omega_{ac}^{2} + k_{h}^{2}c_{s}^{2} + k_{z}^{2}c_{s}^{2},
\end{equation}
where $\omega_{ac}$ is the acoustic cutoff frequency (angular), and $c_s$ is the sound speed. Plugging in the restriction on $k_{z}$ following Eqn.~\ref{eq:kz_limit}, we can write the dispersion relation as:
\begin{equation}
    \omega^2 \gtrsim \omega_{ac}^2 + \kappa\,c_s^2 k_h^2, \qquad
    \kappa = 1 + \left(\frac{\delta h}{\mathrm{FWHM}}\right)^2 > 1. \label{eq:kappa}
\end{equation}

Therefore, for a given FWHM (resolution) and $k_{h}$, only the waves with $\omega\gtrsim\omega{}_{\kappa}=\sqrt{\omega_{ac}^{2} + k_{h}^{2}c_{s}^{2}\kappa{}}$ can contribute to the cross-spectrum and phase differences computed with our method. Since $\kappa{}>1$, $\omega{}_{\kappa}$ is always higher than $\omega{}_{\kappa{}=1}=\sqrt{\omega_{ac}^{2} + k_{h}^{2}c_{s}^{2}}$ (a limiting curve for the dispersion relation in Eq.~\ref{eq:dispersion}). Examples of $\omega{}_{\kappa{}}$ curves are presented in Figure~\ref{fig:Theoretical_curves} for FWHM values of 250\,km, 500\,km, and 1000\,km by solid colored lines (assuming $\delta{}h=285$\,km). In addition, the resolution effectively acts as a low-pass filter, and all waves with the $k_{h}\gtrsim2\pi/\rm{FWHM}$ will effectively be smoothed. Figure~\ref{fig:Theoretical_curves} presents the corresponding $k_{h}$ limits for FWHM values of 250\,km, 500\,km, and 1000\,km by dashed colored lines.
\textbf{\begin{figure*}
    \includegraphics[width=0.90\textwidth]{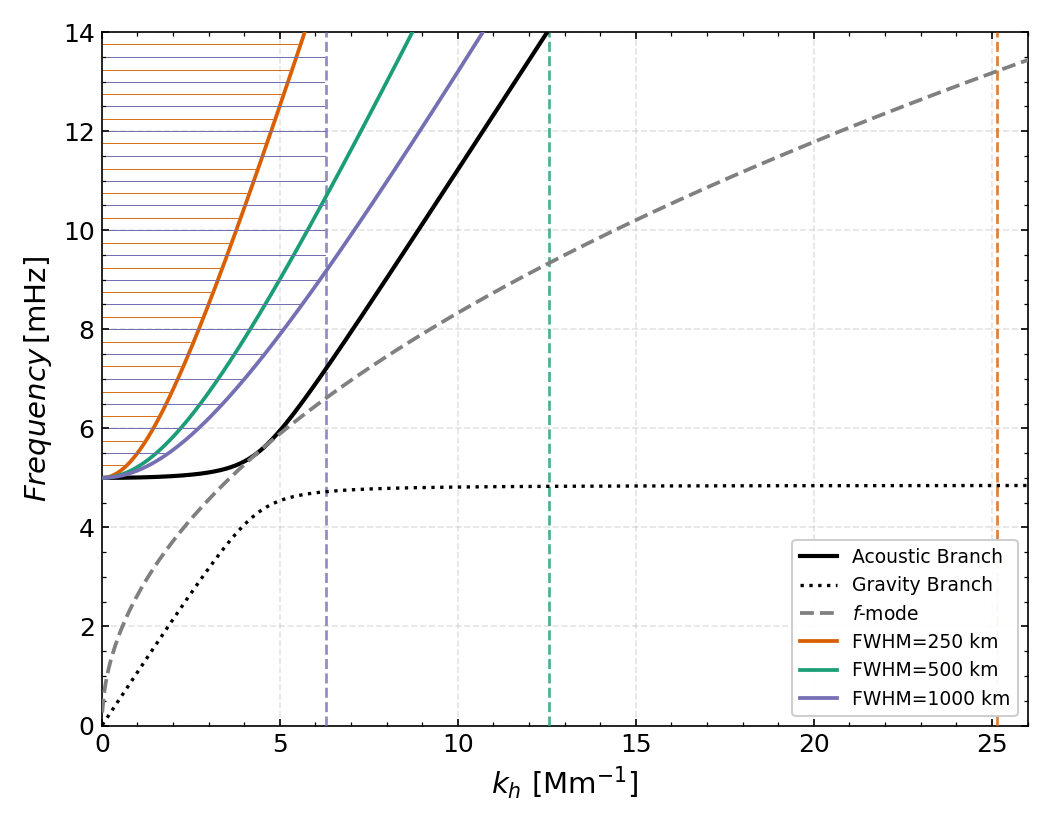}
    \caption{Illustration of the effect of the spatial resolution and implemented averaging strategy on the averaging in the $k_{h}-\nu$ space. The black curves represent the limiting curves derived from local dispersion equations which separate the propagating acoustic, upper-left, and acoustic-gravity, lower/lower-right, wave regions. The gray curve represents the f-mode. The purple, green, and orange curves represent the resulting limits from spatial averaging with FWHM of 250\,km, 500\,km, and 1000\,km (assuming $\delta{}h=285$\,km). The horizontal dashes (orange and purple) represent the zones in the $k_{h}-\nu$ space for 250\,km and 1000\,km resolutions, respectively, where the waves can contribute to the cross-spectrum and phase-difference signals.}
    \label{fig:Theoretical_curves}
    \vspace{-2mm}
\end{figure*}}

Decreasing the spatial resolution therefore has two competing effects. On one hand, $\omega_\kappa$ (as $\kappa \to 1$) becomes closer to the limiting curve for the high-frequency acoustic waves, allowing waves of higher $k_h$ to contribute to the signal. On the other hand, it also moves low-pass cutoff to smaller $k_h$, eventually excluding the higher $k_h$ waves. Figure~\ref{fig:Theoretical_curves} illustrates the combination of these two effects for 1000\,km FWHM. The zone of contributing waves is shaded by purple horizontal lines. Given this observation, we can now qualitatively explain the dynamics of the phase difference behavior in resolution in Figure~\ref{fig:phase}b, which illustrates the increase of the phase difference signal followed, for the most frequencies, with the decrease at high FWHMs. As one decreases the resolution, one permits waves with higher $k_h$ to contribute. However, at the certain resolution, the low-pass filter starts to restrict higher-$k_h$ waves to contribute. Therefore, the observed behavior of the power spectrum and phase difference signal with resolution is not exactly an increase in the contribution of oblique waves with the degrading resolution but a balance between two effects.

\subsection{Comparison of Doppler Velocities with Hydrodynamic Plasma Velocities}\label{sec:plasma-velocities}

\begin{figure}
    \centering
    \includegraphics[width=\textwidth]{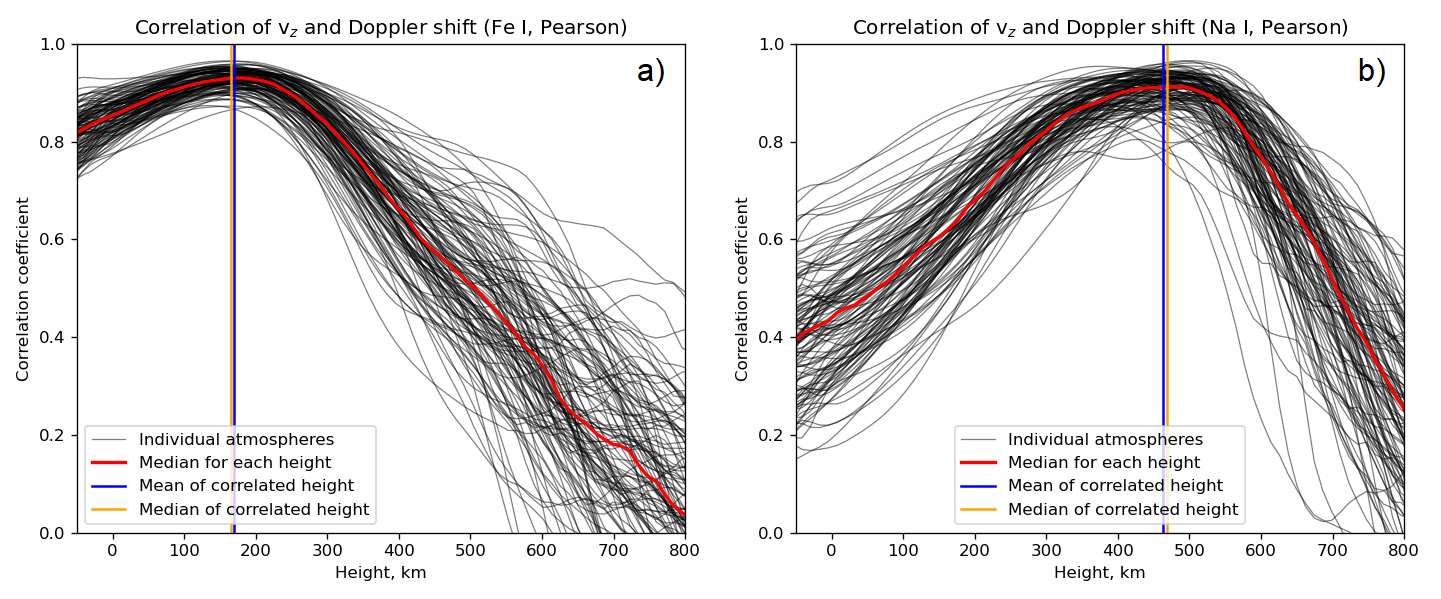}
    \caption{Correlation coefficients of Doppler velocities with the vertical velocities of the atmosphere at different heights for Fe I 6173\,\text{\r{A}} (panel a) and Na I 5890\, \text{\r{A}} (panel b) spectral lines, respectively. Thin black curves correspond to correlation coefficient curves as a function of height for individual data cubes. Red curves indicate the median correlation coefficient at each height. Blue and orange vertical lines mark the maximum height of the mean and median correlation coefficients, respectively.}
    \label{fig:correlation_analysis}
\end{figure}

To validate the established diagnostics via Doppler velocities computed for the synthetic spectral lines, we compare their Fourier analysis results with the Fourier analysis of vertical plasma velocities directly retrieved from the StellarBox simulation. To understand what heights the Doppler velocities of the spectral lines correspond to, we follow the same methodology as in \citet{Kitiashvili2015} and compute the Pearson correlation coefficients between the Doppler velocities and the actual simulated vertical velocities at each height, illustrated in Figure~\ref{fig:correlation_analysis}. It is evident that there is, on average, a height in the atmosphere where the hydrodynamic velocities experience the highest correlation with the Doppler velocities. The height where the Fe I 6173\, {\AA} Doppler velocities have the strongest mean (across datacubes) Pearson correlation with the atmospheric vertical velocities is equal to $169{\pm}{}22$\,km. For Na I 5890\, {\AA} spectral line, this height is $463{\pm}{}41$\,km, resulting in a height difference of $294{\pm}47$\,km. This is in agreement with the height differences computed from the Doppler velocities within the uncertainties (Table~\ref{tab:phi_height}), validating that the phase difference between the spectral line Doppler velocities physically corresponds to the height differences between the layers that these spectral lines represent. 

\begin{figure*}
    \centering
    \includegraphics[width=\textwidth]{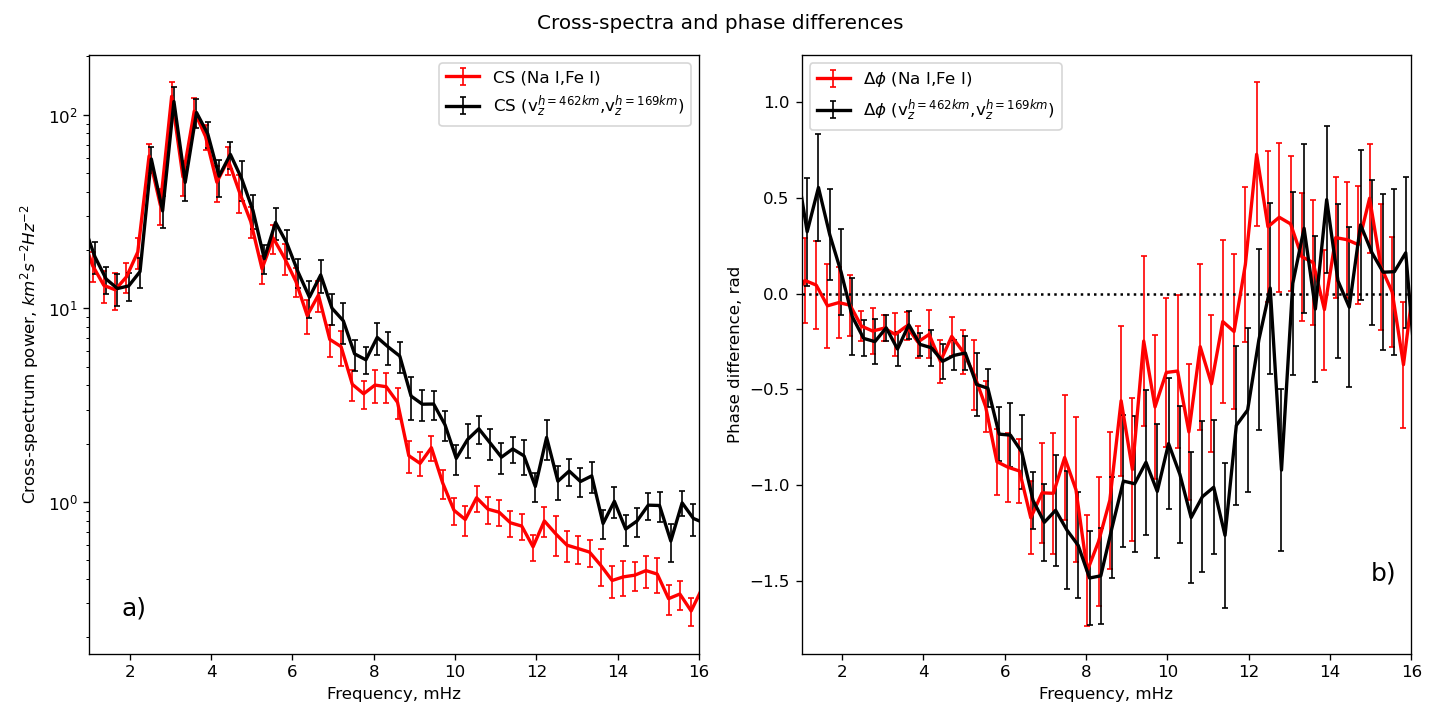}
    \caption{Comparison of the cross-spectra and phase differences for the Doppler velocities and vertical velocities of Fe I 6173\, \text{\r{A}} and Na I 5890\, \text{\r{A}} spectral lines (computed for the resolution of $\sim$1\,Mm)}
    \label{fig:crosspectrum_atmospheric}
\end{figure*}

The cross-spectrum and phase difference for the velocity variations at the strongest correlated heights using the same methodology as was applied to Doppler velocities for the 1\,Mm resolution is shown in Figure~\ref{fig:crosspectrum_atmospheric}. The panel (a) shows a good agreement between the Doppler velocity, red line and the vertical velocity cross-spectrum, black lines, up to $\sim$8\,mHz. Above this frequency, the hydrodynamic velocity cross-spectrum is noticeably stronger. The phase difference shows a strong correlation between the Doppler velocities and vertical velocities up until $\sim 8$\,mHz as well, presented in Figure \ref{fig:crosspectrum_atmospheric}b. This reveals that both the Doppler and hydrodynamic velocities capture the characteristics of upwards propagating acoustic waves. However, a significant divergence arises between the two velocities beyond $\sim$8\,mHz. While both curves reverse direction converging towards zero, an apparent systematic offset persists. Throughout the higher frequency range (8\,mHz to 13\,mHz), the vertical velocities trail behind the Doppler velocities maintaining a greater negative phase difference until $\sim$13\,mHz, where it presumably becomes too close to the Nyquist frequency of $\sim$16.7\,mHz for our sampling. Previously, similar behavior has been noted by \citet{Fleck2021} in their comparison of the observational and modeling data, with the corresponding reasons attributed to the line formation effects. In summary, both the cross-spectra and phase differences point to the disagreement between the hydrodynamic velocity and Doppler velocity oscillations at $\nu{}\gtrsim$8\,mHz which risks the underestimation of the phase lag and cross-spectrum power.

In addition to the analysis of the formation heights, we can compare the kinetic energy proxies of the oscillating plasmas as retrieved from the spectroscopic observations and as directly recovered from the simulation data. For this purpose, we compare the power spectra of the Fe\,I\,6173\,{\AA} and Na\,I\,5890\,{\AA} Doppler shifts. It is important to note that these lines form at different heights and, therefore, in different average densities. To account for varying density, we multiply the Na\,I Doppler velocity power spectrum by a factor of $exp(-\delta{}h/H_{p})$, where $\delta{}h=285$\,km is the height difference retrieved from the phase difference analysis, and $H_{p}$ is a pressure scale height under the isothermal atmosphere approximation obtained using the same parameters as for Eq.~\ref{eq:h_diff}. We also compute the power spectra for the actual vertical velocities in the atmosphere, $V_{z}$, at the strongest-correlated heights, with the velocities scaled with the ratio of the actual densities averaged over the considered heights as well.

\begin{figure*}
    \centering
    \includegraphics[width=\textwidth]{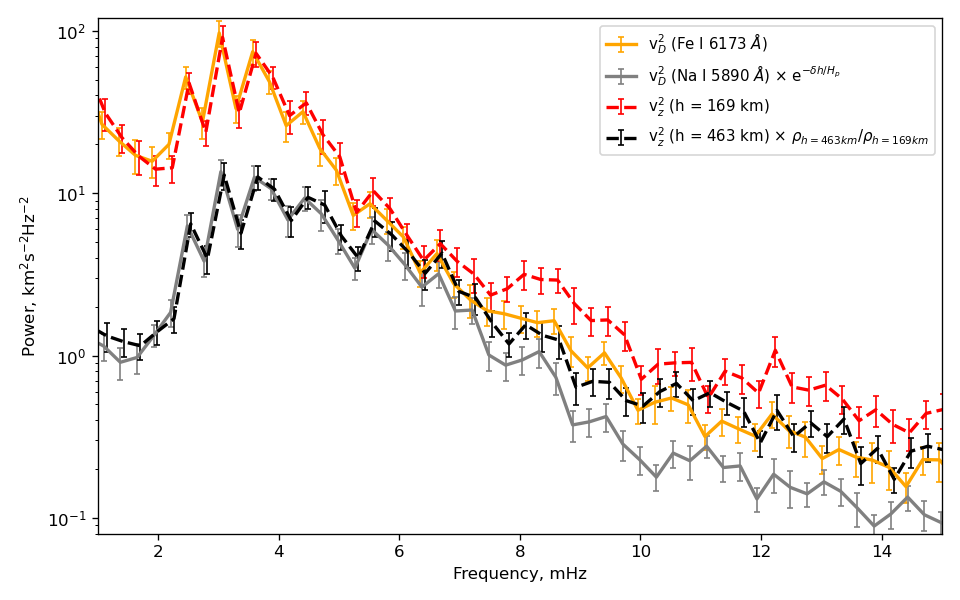}
    \caption{Comparison of the density-normalized power spectra of the Fe\,I\,6173\, \text{\r{A}} and Na\,I\,5890\, \text{\r{A}} Doppler velocity oscillations and the actual density-normalized vertical velocity oscillations at the strongest-correlated heights.}
    \label{fig:kineticenergy_comparison}
\end{figure*}

Figure \ref{fig:kineticenergy_comparison} illustrates this comparison. Our analysis shows that the power spectra of Doppler velocities and the corresponding hydrodynamic vertical velocities agree well up to $\nu\sim$8\,mHz. We note a higher velocity tail for the plasma velocities which suggests greater power residing in higher frequencies, up to twice as much energy than found in the Doppler velocities. We also see (in both cases) a clear damping of waves with frequencies $\nu{}\lesssim{}5$\,mHz, which is congruent with our expectations of the waves below the acoustic cutoff frequency, $\nu{}_{ac}\approx{}5.0$\,mHz. Doppler velocities and vertical velocities, normalized by the pressure scale height and the densities respectively, provide relatively similar values for the frequencies of up to $\nu\sim$8\,mHz. However, the oscillation power computed from Doppler velocities at frequencies $\gtrsim$8\,mHz will result in underestimation of the actual oscillatory powers for those frequencies. The density-scaled power for the Na\,I Doppler velocity and the vertical velocity at $h=463$\,km are lower than the corresponding powers for the Fe\,I Doppler velocity and the vertical velocity at $h=169$\,km, respectively (Figure~\ref{fig:kineticenergy_comparison}).

\begin{figure*}
    \centering
    \includegraphics[width=\textwidth]{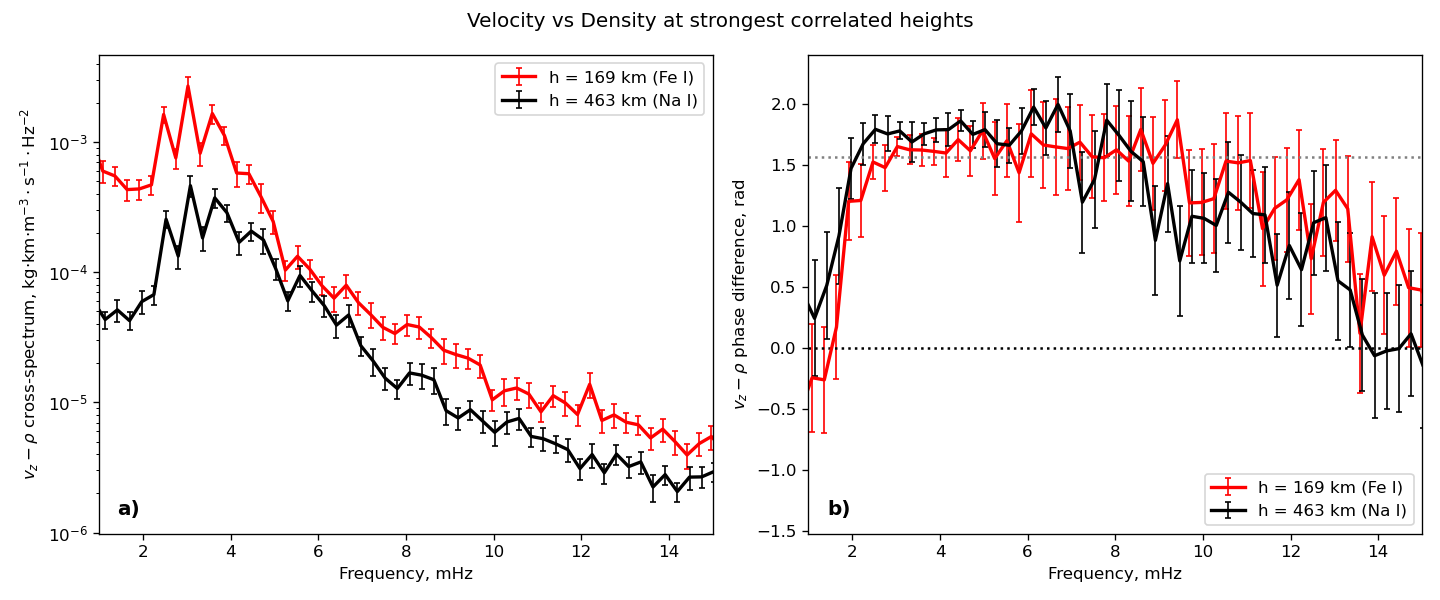}
    \caption{Panel (a) Cross-spectrum of the density and vertical velocity oscillations at the heights of $h=$169\,km (red curve) and $h=$463\,km (black curve). Panel (b) Phase differences between the velocity and density oscillations.}
    \label{fig:nonadiabaticity}
\end{figure*}

\begin{figure*}
    \centering
    \includegraphics[width=\textwidth]{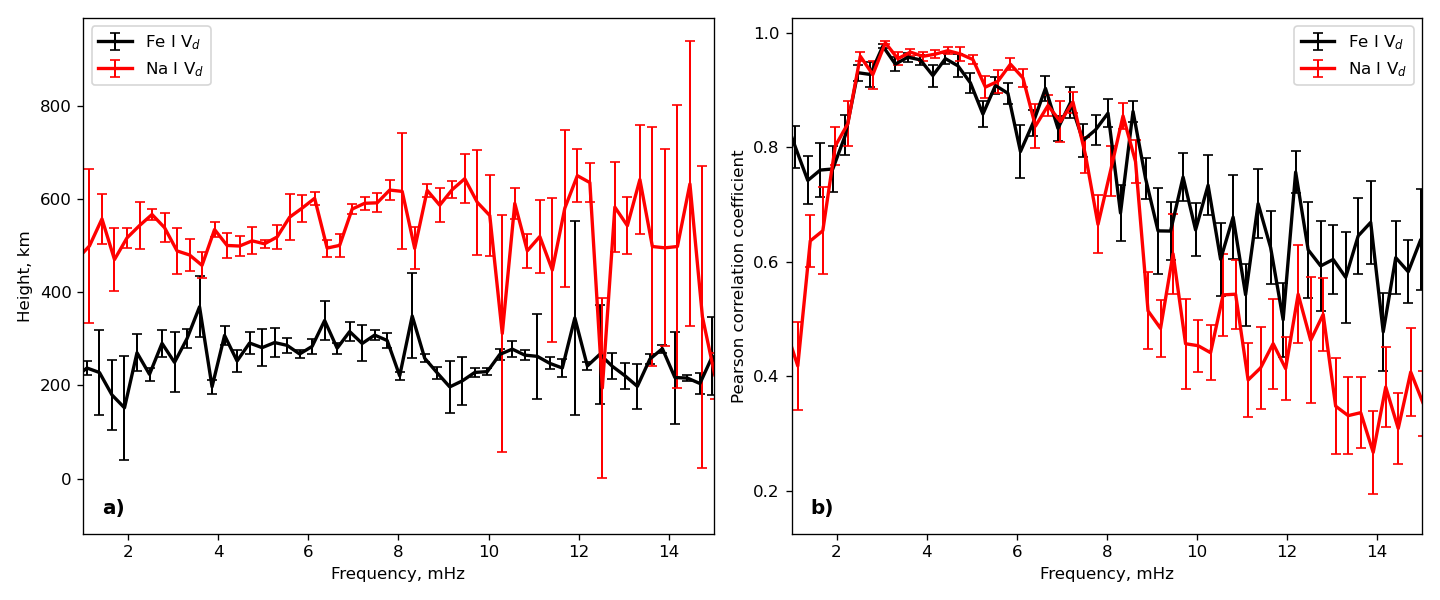}
    \caption{Panel (a) Strongest correlated heights for the Fourier coefficients as functions of frequency. Panel (b) Pearson correlation coefficients for Fe I and Na I Doppler velocities and their respective formation heights.}
    \label{fig:heightcorr-freq}
\end{figure*}

To further understand the reasons for the disagreements in power spectra, cross-spectrum, and phase differences of high-frequency acoustic waves retrieved from Doppler velocity and plasma velocity quantities, we look into the oscillations of the atmospheric densities and vertical velocities. The motivation for this experiment arises from the fact that the spectral line profile Doppler shifts may depend not only on the local plasma velocities but are generally the functions of the overall intensity distribution \citep{Dravins1981IntensityDopplers}, and therefore affected by other atmospheric properties (such as density or temperature). The asynchronous nature of vertical velocity oscillations and oscillations of other atmospheric properties may therefore reduce the cross-spectrum of the studies Fe\,I\,6173 and Na\,I\,5890 Doppler shifts. Figure \ref{fig:nonadiabaticity} illustrates the cross-spectrum and phase difference between the vertical velocities and the densities at the two heights that were most strongly correlated with the Fe\,I\,6173 and Na\,I\,5890 Doppler shifts. In Figure \ref{fig:nonadiabaticity}b, a stable phase shift of about $\sim 1.6$ radians or $\sim 90$ degrees between the two parameters exists within the frequency range of 2\,mHz and 5\,mHz, which is expected for trapped acoustic waves \citep{Giovanelli1978, Nigam1999}. From 5\,mHz to $\nu{}\sim{}8$\,mHz, the phase shift continues to have an average value of about $\sim 1.6$ radians, although the statistical uncertainties increase. At $\nu{}\gtrsim8$\,mHz, the phases between the two parameters at both heights tend toward zero but not as drastically as expected for freely-propagating waves. The uncertainties in phase differences also become higher. 

Overall, this suggests the oscillations of the vertical velocities and densities become less correlated leading to a loss of the cross-spectrum power and a stable phase shift. Therefore, the loss of correlation between the velocities and plasma densities for the high frequency waves may contribute to the turnover of the phase-shifts as mentioned in the Sections \ref{sec:phase_shifts} and \ref{sec:plasma-velocities}. We can briefly and qualitatively discuss the possible reasons for the observed variation of phase difference. First, as the acoustic cutoff frequency is not a solid boundary, there will be a distribution of frequencies that experience partial reflection \citep{Worrall2002,Chaturmutha2024}. It is not until much higher frequencies that the waves will freely travel upward. Second, this mid-frequency regime also experiences wave periods similar to that of the radiative cooling time, which can introduce non-adiabatic radiative damping to the waves \citep{Giovanelli1978}. The radiative damping may therefore act to slow down the slope towards zero phase difference between the velocities and densities.

The physical interpretation of loss in correlation can also be viewed from the perspective of formation heights of the spectral lines themselves \citep{Fleck2021}. Here, instead of correlating the Doppler shifts themselves with the atmospheric vertical velocities, we correlate their Fourier amplitudes as the functions of frequency. Figure~\ref{fig:heightcorr-freq}a shows the highest correlated heights with respect to frequency for the Doppler velocities for the Fe I and Na I spectral lines. Note the greater variation of height beyond 8\,mHz showing the Pearson correlation coefficients of both spectral lines Doppler velocities versus frequency, presented in Figure~\ref{fig:heightcorr-freq}b. Noticeably, the average formation heights remain relatively the same throughout the frequency range investigated. However, as illustrated in Figure~\ref{fig:heightcorr-freq}b, above the acoustic cutoff frequency, the correlation coefficient begins to decrease, especially for the Na I line in red that reach as low as 0.3 for $\nu\approx$14\,mHz. Overall, Figure \ref{fig:heightcorr-freq} illustrates that as the acoustic wave frequency increases, the correlation at any specific height decreases while the range of correlated heights expands, suggesting that spectral lines form over a broader atmospheric slab. A potential physical explanation of this behavior is that, at high frequencies, rapidly-evolving perturbations disturb a stable atmosphere and lead to less localized line formation. In summary, both the increasing uncertainties in the height of formation of the spectral line Doppler shifts themselves along with the potential non-adiabatic nature of oscillations limits the ability to properly diagnose high-frequency ($\nu\gtrsim$\,8\,mHz) acoustic waves.

\section{Conclusions and Future Efforts} \label{sec:Future}

Understanding properties of upward-propagating high-frequency acoustic waves and limitations on their observational diagnostics are crucial for assessing their role in heating the solar chromosphere and corona. In this study, we utilized realistic 3D high-resolution hydrodynamic simulations \citep{Wray2015,Kitiashvili2015}, and radiative transfer with the RH1.5D code \citep{Pereira2015} to synthesize photospheric spectral lines forming at different heights within the atmosphere. We have considered Fe\,I\,6173\,{\AA} spectral line observed by SDO/HMI, Fe\,I\,6301\,{\AA} and Fe\,I\,6302\,{\AA} lines observed by Hinode/SOT, and the upper photospheric Na\,I\,5890\,{\AA} and Na\,I\,5896\,{\AA} observed by several ground-based facilities and SOHO/GOLF, which allowed us to probe the photosphere up to the temperature minimum. The Doppler velocities computed from the certain intensity levels (50\% for Fe\,I and 30\% for Na\,I) along the line wings (i.e., using a bisector method) of all target spectral lines were used to build diagnostics of propagating acoustic waves. Our key findings are as follows:
\begin{itemize}
    \item Different pairs of Fe\,I and Na\,I lines lead to approximately similar behavior of their cross-spectra and phase differences (Figure~\ref{fig:Combined_profiles}).
    \item The analysis of the cross-spectrum between Fe\,I\,6173\,{\AA} and Na\,I\,5890\,{\AA} Doppler shifts shows both the freely-propagating and evanescent acoustic waves. The associated contrast of power spectrum features strengthens with lowering the spatial resolutions, up to $\sim$1.5\,Mm. The phase differences also suggest a resolution dependency. The strongest phase-shifts and the most prominent signatures in the cross-spectrum for high-frequency acoustic waves of $\nu\sim6-7$\,mHz are observed for the spatial averaging scales of $\sim{}1000-2000$\,km (Figure~\ref{fig:phase}), in a qualitative agreement with the scales of freely-propagating waves at these frequencies permitted by the dispersion relation for the stratified medium \citep{Souffrin1966}.
    \item Pearson correlation coefficient analysis shows peak correlation between vertical and Doppler velocities (computed at 1\,Mm resolution) occurring at atmospheric heights of 169$\pm$22\,km for Fe\,I\,6173\,{\AA} and 463$\pm$41\,km for Na\,I\,5890\,{\AA}. The resulting height difference of 294$\pm$47\,km closely matches the 285$\pm$12\,km height difference obtained from the phase differences in 6-7\,mHz range.
    \item The cross-spectra and phase differences in $\nu{}-k_h$ space allow one to see different wave regimes where we resolved both acoustic and atmospheric gravity waves in the simulation. The corresponding relations confirm the resolution dependence of the observed waves.
    \item The power spectra, cross-spectra, and phase differences of the Fe\,I\,6173\,{\AA} and Na\,I\,5890\,{\AA} Doppler shifts have good agreement with the corresponding quantities computed from the vertical atmospheric velocities at the heights where the Pearson correlation is the highest, up to $\nu{}\sim{}8$\,mHz. For higher frequencies, all three parameters shows a divergence where the Doppler velocities trail behind the plasma velocities. Plasma velocities provide stronger cross-spectra, greater power, and larger phase difference (Figure~\ref{fig:crosspectrum_atmospheric}). Given the work reporting that $\geq{}10$\,mHz frequencies may be necessary to fill in the missing acoustic flux \citep{BelloGonzlez2009,BelloGonzlez2010,Sobotka2016}, this finding may provide significant restrictions on high-frequency wave energy diagnostics from spectral line observations.
    \item The density-normalized power spectrum of Fe\,I\,6173\,{\AA} and Na\,I\,5890\,{\AA} displays the damping of the oscillation energy in the 2-5\,mHz range with height. The oscillation energies of Doppler and plamsa velocities computed for Na I are weaker in comparison to Fe I energies (Figure~\ref{fig:kineticenergy_comparison}). 
    \item The possible interpretations for the divergence of the Doppler shift-retrieved power spectra, cross-spectra, and phase differences with respect to the plasma velocity-retrieved counterparts at $\nu{}\gtrsim8$\,mHz includes (a) asynchronous nature of oscillations of vertical velocities and plasma density at that frequencies, and (b) increasing uncertainties in the heights associated with the Na\,I and Fe\,I spectral line Doppler shifts at higher frequencies.
\end{itemize}

The results presented in this paper illustrates the importance of resolution in capturing the full picture of propagating acoustic waves and their interactions with the stratified solar atmospheric plasmas. Overall, the study indicates limitations to high-frequency wave diagnostics if utilizing Doppler shifts for $\nu{}\gtrsim8$\,mHz range. Future focus for this study includes diagnostic comparisons between hydrodynamic (HD) and magneto-hydrodynamic (MHD) simulations of the lower solar atmosphere. As we use Doppler velocities to probe wave propagation, it will be of interest to view the variations of propagating waves and the energy they carry in the presence of a magnetic field strength analogous to the quiet Sun. Additionally, we will use photospheric observations to confirm developed diagnostics from HD and MHD models.

\section{Acknowledgments}
\begin{acknowledgments}
    We would like to thank Stuart Jefferies for his expertise along with his thoughtful insights into the analysis that strengthened the paper's message. This work was partially supported by NASA's Diversify, Realize, Integrate, Venture, Educate (DRIVE) Science Center grant \#80NSSC22M0162 of the Consequences of Fields and Flows in the Interior and Exterior of the Sun (COFFIES) center. VMS also thanks the NSF FDSS grant \#1936361. Computational resources supporting this work were provided by the NASA High-End Computing (HEC) Program through the NASA Advanced Supercomputing (NAS) Division at Ames Research Center.
\end{acknowledgments}




\bibliography{references_waves}{}
\bibliographystyle{aasjournal}



\end{document}